\pdfoutput=1

\documentclass{article}
\usepackage[numbers]{natbib}
\usepackage[utf8]{inputenc}
\usepackage[T1]{fontenc}
\usepackage{authblk}
\usepackage{geometry}
\usepackage{amsmath,amssymb,amsfonts}
\usepackage{amsthm}
\usepackage{booktabs}
\usepackage{tabularx}
\usepackage{array}
\usepackage{graphicx}
\usepackage{microtype}
\usepackage{xcolor}
\usepackage{tikz}
\usetikzlibrary{arrows.meta,calc,patterns,shapes.geometric}
\definecolor{margFill}{HTML}{E6EBF1}
\definecolor{margLine}{HTML}{667389}
\definecolor{singleFill}{HTML}{BCD3EB}
\definecolor{singleLine}{HTML}{4C7DB4}
\definecolor{bandFill}{HTML}{79A9D9}
\definecolor{bandLine}{HTML}{28599A}
\definecolor{exactFill}{HTML}{2E6AAE}
\definecolor{exactLine}{HTML}{163A66}
\definecolor{refCol}{HTML}{C2410C}
\definecolor{longCol}{HTML}{2166AC}
\definecolor{shortCol}{HTML}{B2182B}
\tikzset{
  paperfig/.style={font=\small, line width=0.5pt, >={Stealth[length=4pt]}},
  small/.style={font=\footnotesize},
  title/.style={font=\small\bfseries},
  axis/.style={draw=black!60, line width=0.5pt},
  gridline/.style={draw=black!10, line width=0.4pt},
  guide/.style={draw=black!35, line width=0.4pt, dash pattern=on 0.8pt off 1.2pt},
  ref/.style={draw=refCol, line width=1.1pt, dash pattern=on 3pt off 1.8pt},
  refhalo/.style={draw=white, line width=2.6pt},
  band025/.style={draw=bandLine, line width=0.9pt, dash pattern=on 2.6pt off 1.6pt},
  band01/.style={draw=bandLine, line width=1.2pt, line cap=round, dash pattern=on 0pt off 2.2pt},
  refmark/.style={diamond, fill=refCol, draw=white, line width=0.5pt, minimum size=6.5pt, inner sep=0pt},
}
\usepackage[scaled=0.95]{helvet}
\usepackage{sansmath}
\usepackage{hyperref}
\newcommand*{\doi}[1]{\href{https://doi.org/#1}{doi:\nolinkurl{#1}}}
\usepackage[capitalise,noabbrev]{cleveref}
\usepackage{thmtools}

\declaretheorem[name=Theorem,numberwithin=section]{theorem}
\declaretheorem[name=Proposition,sibling=theorem]{proposition}

\declaretheorem[name=Lemma,sibling=theorem]{lemma}
\declaretheorem[name=Definition,sibling=theorem]{definition}
\declaretheorem[name=Assumption,sibling=theorem]{assumption}
\declaretheorem[name=Remark,sibling=theorem]{remark}

\crefname{theorem}{Theorem}{Theorems}
\Crefname{theorem}{Theorem}{Theorems}
\crefname{proposition}{Proposition}{Propositions}
\Crefname{proposition}{Proposition}{Propositions}
\crefname{corollary}{Corollary}{Corollaries}
\Crefname{corollary}{Corollary}{Corollaries}
\crefname{lemma}{Lemma}{Lemmas}
\Crefname{lemma}{Lemma}{Lemmas}
\crefname{definition}{Definition}{Definitions}
\Crefname{definition}{Definition}{Definitions}
\crefname{assumption}{Assumption}{Assumptions}
\Crefname{assumption}{Assumption}{Assumptions}
\crefname{remark}{Remark}{Remarks}
\Crefname{remark}{Remark}{Remarks}

\newcommand{\R}{\mathbb{R}}
\newcommand{\E}{\mathbb{E}}
\newcommand{\cM}{\mathcal{M}}
\newcommand{\cH}{\mathcal{H}}
\newcommand{\cK}{\mathcal{K}}
\newcommand{\cX}{\mathcal{X}}

\newcommand{\ri}{\operatorname{ri}}

\newcolumntype{Y}{>{\raggedright\arraybackslash}X}

\title{Observable-Augmented Martingale Optimal Transport for Robust Pricing and Hedging of Multi-Asset Exotics}

\author[1]{Charlie Che\thanks{Authors are listed in alphabetical order by last name.}\thanks{charlie.che@jpmchase.com}}
\author[2]{Pradeepta Das$^\ast$\thanks{pradeepta.das@jpmorgan.com}}
\author[3]{Tongseok Lim$^\ast$\thanks{lim336@purdue.edu}}
\author[4]{Yue Sun$^\ast$\thanks{yue.sun@jpmorgan.com}}

\affil[1]{Quantitative Trading \& Research, JPMorganChase, New York, NY 10017, USA}
\affil[2]{Equity Derivatives Group, JPMorganChase, New York, NY 10017, USA}
\affil[3]{Mitch Daniels School of Business, Purdue University, West Lafayette, IN 47907, USA}
\affil[4]{Global Technology Applied Research, JPMorganChase, New York, NY 10001, USA}

\date{December 5, 2026}

\begin{document}

\maketitle

\begin{abstract}
Multi-period multi-asset martingale optimal transport (MOT) fixes the one-dimensional risk-neutral marginals of each asset at each date but leaves cross-asset and intertemporal dependence largely unspecified.
We augment this framework with finitely many statically traded observables for robust pricing and hedging.
This observable-augmented MOT (OA-MOT) adds linear pricing constraints to one-dimensional marginal calibration, with multipliers that are static positions enlarging the static hedge space beyond separable vanilla portfolios.
Under continuous separable integrable growth bounds and a relative-interior condition on observable prices, we prove augmented duality and show that an optimal martingale law and optimal observable multipliers exist, including for barrier payoffs and observables with marginal-null discontinuities.
Under irreducibility of the marginal sequences, we also obtain a limiting global hedge with the contact-set property, whose individual static potentials need not be integrable.
We then construct the corresponding sparse linear programs, whose optimal row duals are explicit super- and sub-hedging certificates.
We test the method on a three-year SPX/NDX worst-of autocallable with annual observation dates, on grids with $10^{12}$ paths.
When the marginals and 30 observable prices come from a synthetic martingale law and are imposed exactly, the prices narrow the robust interval by 47\%--66\% across four dependence scenarios.
When the marginals, the 30 prices and an autocall price come from an independent benchmark pricing library and the observable prices are imposed in $\pm5\%$ bands, the interval narrows by 48\% and contains the benchmark autocall price.
\end{abstract}

\section{Introduction}
\label{sec:introduction}

Robust pricing and hedging of exotic derivatives can be formulated as an optimization over all martingale models consistent with market information.
Early work on the robust hedging of exotic options treats the lookback option \cite{Hobson1998} and barrier options when calls are traded \cite{BrownHobsonRogers2001}.
Later work derives robust bounds and hedges for double no-touch options given the prices of calls and digital calls \cite{CoxObloj2011}, and for weighted variance swaps given the prices of finitely many puts that mature with the swap \cite{DavisOblojRaval2014}.
Martingale optimal transport (MOT) provides the mathematical foundation for this approach in the one-dimensional setting \cite{BeiglboeckHenryLaborderePenkner2013,BeiglboeckJuillet2016,HenryLabordereTouzi2016}, with complete duality in a quasi-sure formulation developed in \cite{BNT2017} and pointwise dual attainment for costs semiconvex in the second variable established in \cite{BeiglboeckLimObloj2019}; see \cite{HenryLabordere2017} for a monograph.
Following the terminology of \cite{CheLimSun2026}, we use MOT throughout, including for the multi-period multi-asset and multimarginal settings, for which the name vectorial MOT (VMOT) is also used \cite{CheLimSun2026,HiewLimPassDeSouza2023}.
Multi-period extensions prescribe marginals at several dates \cite{HenryLabordereOblojSpoidaTouzi2016,NutzStebeggTan2020,Sester2024_MultiMarginalDuality}, multi-asset extensions study vector-valued underlyings \cite{DeMarchTouzi2019,EcksteinGuoLimObloj2021,HiewLimPassDeSouza2023}, and dual attainment in the multi-period multi-asset setting is established in \cite{CheLimSun2026}.
Computational methods include linear programming on discretized marginals \cite{GuoObloj2019,EcksteinGuoLimObloj2021,CheLimSun2026}, a Sinkhorn algorithm \cite{HiewLimPassDeSouza2023} and neural networks \cite{EcksteinGuoLimObloj2021,NeufeldSester2023_DeepLearningMOT}.
These works provide the framework needed for the present application.
In continuous time, superhedging given marginals has a dual formulation as an MOT problem \cite{GalichonHenryLabordereTouzi2014}, and robust superhedging on path space, as in Dolinsky and Soner \cite{DolinskySoner2014_MOT_RobustHedging_CT}, gives pathwise duality under marginal calibration.
Neither of these works addresses the finite family of traded cross-asset path observables considered here.

Several works study how additional market information tightens robust bounds.
For a single underlying, MOT price bounds for exotic derivatives can be tightened by information on the variance of returns \cite{LutkebohmertSester2019} and by dynamic trading in finitely many options \cite{NeufeldSester2021_DynamicOptionTrading}, and Sester \cite{Sester2023_IntermediateMarginals} characterizes when call prices at intermediate maturities improve them.
For several assets, Hobson, Laurence and Wang \cite{HobsonLaurenceWang2005} derive static-arbitrage upper bounds for basket options given vanilla prices.
Basket, spread, and other option-implied constraints on the dependence between assets have been incorporated in copula, finite-dimensional optimal-transport or robust-pricing formulations \cite{LuxPapapantoleon2017,NeufeldPapapantoleonXiang2023,DeGennaroAquinoBernard2020,AnsariLutkebohmertNeufeldSester2023_ImprovedRobustBounds}.
The McCormick martingale optimal transport framework of \cite{BayraktarHanNorgilas2026} imposes relaxed causality constraints among assets, while bid-ask MOT formulations such as \cite{LiangNutzShengTissotDaguette2026_BAMOT} treat quoted instruments through price intervals.
These works motivate the use of additional traded information, but our emphasis is different: we keep the multi-period multi-asset MOT structure, add a finite family of payoff-aligned path observables, and identify the resulting observable multipliers as explicit static hedge positions.

Joint-law recovery and static spanning are related lines of work.  In liquid FX triangles, the cross smile carries substantially more information about the joint law, and Austing \cite{Austing2011_RepricingCrossSmile} uses it to construct an analytic joint density that reprices all three smiles.  Static spanning results for multi-asset payoffs \cite{Bossu2021,BossuCrepeyNguyen2025} describe when non-separable claims can be represented or approximated by richer instrument families, and Cui and Xu \cite{CuiXu2022} extend the spanning formula of Carr and Madan \cite{CarrMadan1998} to higher dimensions.  Our setting is more conservative: the observable family is finite, selected for the risk drivers of a worst-of autocallable, and used to shrink the calibrated martingale set rather than to recover the full joint law.

The central difficulty in multi-asset robust pricing is that vanilla option smiles determine only one-dimensional marginals.  They do not determine the joint distribution of the asset vector at a fixed date, nor the joint law of the full multi-date path.  For a worst-of autocallable, this missing information is the economically relevant uncertainty, because the payoff depends on joint knock-out probabilities, worst-of knock-in events, relative performance, and the intertemporal evolution of the worst-of process.

We impose quoted or benchmark prices for a finite family of statically traded observables $\Psi_1,\ldots,\Psi_m$ as constraints on the MOT feasible set, and call the resulting formulation observable-augmented MOT (OA-MOT).
The observables target cross-asset dependence, barrier event probabilities, single-name path dependence, and worst-of transitions between monitoring dates.
The augmented problem remains a convex optimization over martingale measures, and its dual introduces one scalar multiplier per observable.
Each multiplier is a static position in the corresponding observable.
Under marginal constraints alone, the static hedge space $\cH_{\mathrm{sep}}$ consists of separable sums of single-name potentials; with observables it becomes $\cH_{\mathrm{sep}} + \operatorname{span}\{\Psi_1,\ldots,\Psi_m\}$.
Non-separable observables, such as worst-of calls or worst-of digitals, therefore enter the dual hedge as static cross-asset instruments outside $\cH_{\mathrm{sep}}$.

We prove augmented duality by separating the finite-dimensional observable multipliers from the MOT hedge problem.  A supporting hyperplane to the constrained value function gives an optimal observable multiplier when the prescribed price lies in the relative interior of the attainable-price set.  Pointwise MOT duality then gives the representation without requiring irreducibility.  Continuous separable integrable growth bounds allow sign-compatible semicontinuous envelopes to handle marginal-null barrier discontinuities of both the observables and the target payoff.  Under irreducibility, the attainment construction of \cite{CheLimSun2026} also gives limiting static potentials and a global predictable hedge that agrees with the payoff under every primal optimizer.  The approximating ordinary hedge costs converge to the robust bound; the limiting static potentials need not have separate finite marginal integrals.

Finally, we connect the continuous formulation to large sparse linear programs (LPs) and show how primal-dual LP solutions provide hedge certificates.  The numerical study considers a three-year SPX/NDX worst-of autocallable with annual observation dates.  We first report a controlled synthetic experiment, in which an exact martingale reference law is generated on a finite grid before its marginals and observable prices are computed from it.  This guarantees exact finite-LP feasibility while allowing dependence to vary with the one-dimensional marginals fixed.  We then report a benchmark experiment, in which the marginals, 30 observable prices and an autocall price all come from an independent benchmark pricing library for the same market date.  This experiment tests whether externally generated observable constraints tighten certified OA-MOT bounds on a separately constructed finite transport grid, and whether the resulting interval contains the benchmark autocall price.  Because the benchmark library and the transport LP use different state-space discretizations, the marginals are coarsened so that exact martingale constraints remain feasible, the external prices are imposed as declared bands, and finite-grid attainable-price bounds are computed before the bands are imposed.

In applications, the marginals and observable prices would be implied by market quotations,
such as vanilla option prices and broker quotes,
while the autocallable would be valued with the market participant's own pricing model.
In the benchmark experiment, conventional pricing models generate both these inputs and a model price for the autocallable,
which gives a controlled setting for testing the framework on externally generated inputs.
The method does not depend on how the inputs are generated:
the marginals and observable prices enter the LPs as exogenous data,
and the model price is used only to assess the resulting bounds.
Because the vanilla options and observables are also instruments available for hedging,
the bounds and their hedge certificates can also inform quoting and hedging decisions (\Cref{app:grid_benchmark}).
Empirically, Chen et al.~\cite{ChenQiQueSesterZhang2026} find on historical option prices of S\&P~500 constituents that model-free superhedging is only marginally more conservative than industry-standard models such as the Heston model.

\section{Observable-Augmented MOT}
\label{sec:oa_mot}

We index the marginal dates by $t\in[N]:=\{1,\ldots,N\}$, the assets by $i\in[d]$ and the additional traded observables by $\ell\in[m]$.

Let $X_t=(X_{t,1},\ldots,X_{t,d})$, $t\in[N]$, denote the discounted or forward-normalized price process on
\begin{equation*}
    \Omega := (\R_+^d)^N.
\end{equation*}
For each date $t$ and asset $i$, let $\mu_{t,i}$ be the one-dimensional marginal law inferred from the corresponding vanilla option smile, with finite first moment.  We write $\mu_t=(\mu_{t,1},\ldots,\mu_{t,d})$ and $\mu=(\mu_1,\ldots,\mu_N)$.  We write $\cM(\mu)$ for the set of probability measures $\pi$ on $\Omega$ such that $X$ is a martingale with respect to its full natural filtration under $\pi$ and $X_{t,i}\sim\mu_{t,i}$ for every $(t,i)$.

For a measurable payoff $\Phi:\Omega\to\R$, the classical robust upper and lower bounds are
\begin{equation*}
    \overline P_0(\Phi) := \sup_{\pi\in\cM(\mu)} \E_\pi[\Phi],
    \qquad
    \underline P_0(\Phi) := \inf_{\pi\in\cM(\mu)} \E_\pi[\Phi].
\end{equation*}
The set $\cM(\mu)$ is typically large in multi-asset applications because one-dimensional marginals do not identify cross-sectional dependence or intertemporal dependence.

\subsection{Finite traded observables}
\label{subsec:observables}

Let
\begin{equation*}
    \Psi_1,\ldots,\Psi_m:\Omega\to\R
\end{equation*}
be a finite collection of statically traded, quoted, or benchmark-priced observables, with target prices $p_1,\ldots,p_m$.  The observable-augmented feasible set is
\begin{equation}
\label{eq:augmented_feasible_set}
    \cM(\mu,p)
    :=
    \left\{\pi\in\cM(\mu):\E_\pi[\Psi_\ell]=p_\ell,
    \ \ell=1,\ldots,m\right\}.
\end{equation}
The augmented robust upper and lower bounds are
\begin{equation*}
    \overline P(\Phi) := \sup_{\pi\in\cM(\mu,p)}\E_\pi[\Phi],
    \qquad
    \underline P(\Phi) := \inf_{\pi\in\cM(\mu,p)}\E_\pi[\Phi].
\end{equation*}
The constraints in \eqref{eq:augmented_feasible_set} are linear in $\pi$, so the feasible set remains convex.  Adding observables cannot increase the upper bound or decrease the lower bound, provided the augmented set is nonempty.

\begin{definition}
\label{def:admissible_observable}
A measurable observable $\Psi:\Omega\to\R$ is admissible relative to $\mu$ if there are nonnegative functions $g_{t,i}\in L^1(\mu_{t,i})$ and a constant $C<\infty$ such that
\begin{equation*}
    |\Psi(\omega)|
    \le C + \sum_{t=1}^N\sum_{i=1}^d g_{t,i}(X_{t,i}(\omega)),
    \qquad \omega\in\Omega.
\end{equation*}
\end{definition}

This condition guarantees that $\E_\pi[|\Psi|]<\infty$ for every $\pi\in\cM(\mu)$.

\subsection{Observable family used in the numerical study}
\label{subsec:observable_family}

The numerical study has two assets, SPX and NDX, and $N=3$ monitoring dates $T_1,T_2,T_3$.
Let $S_{t,i}$ denote the level of asset $i$ at $T_t$, and $S_{0,i}$ its contractual initial reference level.
Write $F_{t,i}$ for the forward level at $T_t$ in units of $S_{0,i}$.
The numerical experiments use forward-normalized martingale coordinates $X_{t,i}$ and deterministic discount and forward factors.
Define the spot-normalized performance by
\begin{equation}
\label{eq:performance_normalization}
    Y_{t,i}:=\frac{S_{t,i}}{S_{0,i}}=F_{t,i}X_{t,i}.
\end{equation}
The synthetic experiment takes $F_{t,i}=1$, so $Y_{t,i}=X_{t,i}$; the benchmark experiment uses the forward factors in \Cref{tab:benchmark_marginal_means}.
Let $D_t$ denote the discount factor to $T_t$.
Both experiments use a 30-instrument set: 12 worst-of calls with strikes $K\in\{1.00,1.05,1.10,1.20\}$, six single-name up-and-out calls, two single-name down-and-in puts, nine worst-of digitals, and one exchange option.
Their payoffs, written as functions of $X$ through $Y$, are
\begin{align}
\label{eq:wo_call_observable}
    \Psi^{\mathrm{WO}}_{t,K}(X)
    &:= D_t\bigl(\min(Y_{t,\mathrm{SPX}},Y_{t,\mathrm{NDX}})-K\bigr)^+,
    && t=1,2,3,\\
\label{eq:uo_call_observable}
    \Psi^{\mathrm{UO}}_{i,t}(X)
    &:= D_t(Y_{t,i}-1)^+\prod_{s=1}^t\mathbf{1}_{\{Y_{s,i}<1.20\}},
    && i\in\{\mathrm{SPX},\mathrm{NDX}\},\ t=1,2,3,\\
\label{eq:di_put_observable}
    \Psi^{\mathrm{DI}}_i(X)
    &:= D_3(1-Y_{3,i})^+\mathbf{1}_{\{\min(Y_{1,i},Y_{2,i},Y_{3,i})\le0.60\}},
    && i\in\{\mathrm{SPX},\mathrm{NDX}\},\\
\label{eq:ko_digital_observable}
    \Psi^{\mathrm{KO}}_t(X)
    &:= D_t\mathbf{1}_{\{\min(Y_{t,\mathrm{SPX}},Y_{t,\mathrm{NDX}})\ge1.20\}},
    && t=1,2,3,\\
\label{eq:ki_digital_observable}
    \Psi^{\mathrm{KI}}_t(X)
    &:= D_t\mathbf{1}_{\{\min(Y_{t,\mathrm{SPX}},Y_{t,\mathrm{NDX}})\le0.60\}},
    && t=1,2,3,\\
\label{eq:exchange_observable}
    \Psi^{\mathrm{EX}}(X)
    &:= D_3(Y_{3,\mathrm{SPX}}-Y_{3,\mathrm{NDX}})^+.
\end{align}
The superscripts abbreviate worst-of (WO), up-and-out (UO), down-and-in (DI), knock-out (KO), knock-in (KI), and exchange (EX).
The nine digitals comprise the three knock-out payoffs \eqref{eq:ko_digital_observable}, the three knock-in payoffs \eqref{eq:ki_digital_observable}, and three further payoffs obtained from \eqref{eq:ko_digital_observable} by replacing the level $1.20$ with $1.10$.
The worst-of calls \eqref{eq:wo_call_observable}, the digitals, and the exchange option \eqref{eq:exchange_observable} are cross-asset observables; the up-and-out calls \eqref{eq:uo_call_observable} and down-and-in puts \eqref{eq:di_put_observable} add single-name path information around the autocall barriers.
The synthetic experiment imposes their prices as exact equalities and, in one variant, as $\pm5\%$ bands.
The benchmark experiment imposes the prices of the benchmark library as $\pm5\%$ bands, which are screened against finite-grid attainable-price bounds before they are imposed, as described in \Cref{subsec:external_benchmark}.

\subsection{Payoff-aligned observable design}
\label{subsec:payoff_aligned_design}

Admissibility is only a well-posedness condition.  The useful observables are those that remove degrees of freedom in $\cM(\mu)$ that are material for the payoff.  For worst-of autocallables with discrete monitoring, the important directions are joint knock-out probabilities at observation dates; worst-of knock-in probabilities and terminal worst-of loss severity; cross-asset ranking, co-movement, and dispersion; and transitions of the worst-of process between monitoring dates.  The observable sets used in \Cref{sec:numerics} target these directions.

\section{Duality and Static Hedge-Space Enlargement}
\label{sec:duality}

The dual problem has the usual semi-static form of MOT duality \cite{BeiglboeckHenryLaborderePenkner2013} and of discrete-time superhedging with statically traded options \cite{AcciaioBeiglboeckPenknerSchachermayer2016,BouchardNutz2015}: static marginal potentials, dynamic predictable trading, and static positions in the traded observables.
Here the payoff $\Phi$ is a function of the path; the autocallable of \Cref{sec:numerics} is called automatically, without an exercise decision.
For American options, whose holder chooses the exercise date, the pricing--hedging duality may fail in its original formulation and is recovered on an enlarged space, both in the setup of Bouchard and Nutz and in the MOT setup \cite{AksamitDengOblojTan2019}.

Let $\varphi_{t,i}$ be marginal potentials and let $h_{t,i}$ be predictable strategies.  For a path $x=(x_1,\ldots,x_N)\in\Omega$, write $\bar x_t=(x_1,\ldots,x_t)$.  The dynamic trading gain is
\begin{equation*}
    (h\cdot x)_N
    :=
    \sum_{t=1}^{N-1}\sum_{i=1}^d
        h_{t,i}(\bar x_t)(x_{t+1,i}-x_{t,i}).
\end{equation*}

\begin{definition}
\label{def:negligibly_discontinuous}
An admissible function is negligibly discontinuous if its discontinuity set is contained in a finite union of coordinate hyperplanes $\{X_{t,i}=B\}$, where $\mu_{t,i}(\{B\})=0$ for the corresponding marginal.
In particular, it is continuous outside a universal $\cM(\mu)$-null set.
\end{definition}

\begin{assumption}[Payoff and observable regularity]
\label{ass:regularity}
The payoff $\Phi:\Omega\to\R$ is upper semicontinuous or negligibly discontinuous and satisfies
\begin{equation*}
    |\Phi(x)|\le C_\Phi+\sum_{t=1}^N\sum_{i=1}^d v_{t,i}(x_{t,i}),
    \qquad v_{t,i}\in L^1(\mu_{t,i}),
\end{equation*}
for nonnegative continuous functions $v_{t,i}$ and a constant $C_\Phi<\infty$.
Each observable $\Psi_\ell$ is continuous or negligibly discontinuous and satisfies the admissibility bound of \Cref{def:admissible_observable} with nonnegative continuous marginally integrable majorants $g_{\ell,t,i}$ and a constant $C_\ell<\infty$.
\end{assumption}

\begin{assumption}[Observable constraint qualification]
\label{ass:observable_cq}
The augmented feasible set $\cM(\mu,p)$ is nonempty, and $p$ belongs to the relative interior of the attainable observable-price set
\begin{equation*}
    \cK
    :=
    \left\{(\E_\pi[\Psi_1],\ldots,\E_\pi[\Psi_m]):\pi\in\cM(\mu)\right\}.
\end{equation*}
\end{assumption}

\begin{theorem}[Observable-augmented dual representation]
\label{thm:augmented_duality}
Assume \Cref{ass:regularity,ass:observable_cq} hold.  Then the augmented upper bound admits the dual representation
\begin{equation}
\label{eq:augmented_dual}
    \overline P(\Phi)
    =
    \inf_{\varphi,h,\alpha}
    \left\{
        \sum_{t=1}^N\sum_{i=1}^d
        \int \varphi_{t,i}\,d\mu_{t,i}
        +
        \sum_{\ell=1}^m \alpha_\ell p_\ell
    \right\},
\end{equation}
where the infimum is over Borel potentials $\varphi_{t,i}\in L^1(\mu_{t,i})$, bounded Borel predictable strategies $h_{t,i}$, and $\alpha\in\R^m$ satisfying the pathwise inequality
\begin{equation}
\label{eq:augmented_superhedge}
    \Phi(x)
    \le
    \sum_{t=1}^N\sum_{i=1}^d \varphi_{t,i}(x_{t,i})
    +
    \sum_{\ell=1}^m \alpha_\ell \Psi_\ell(x)
    +
    (h\cdot x)_N,
    \qquad x\in\Omega.
\end{equation}
A primal optimizer exists, and the outer minimization over observable multipliers has an optimizer as specified in \eqref{eq:appendix_outer_dual}.
The lower bound follows by applying the same result to $-\Phi$ when $\Phi$ is lower semicontinuous or negligibly discontinuous with the stated growth bound.
\end{theorem}

The proof is given in \Cref{app:attainment}.
Irreducibility is not needed for this representation; it enters the limiting-hedge result below.

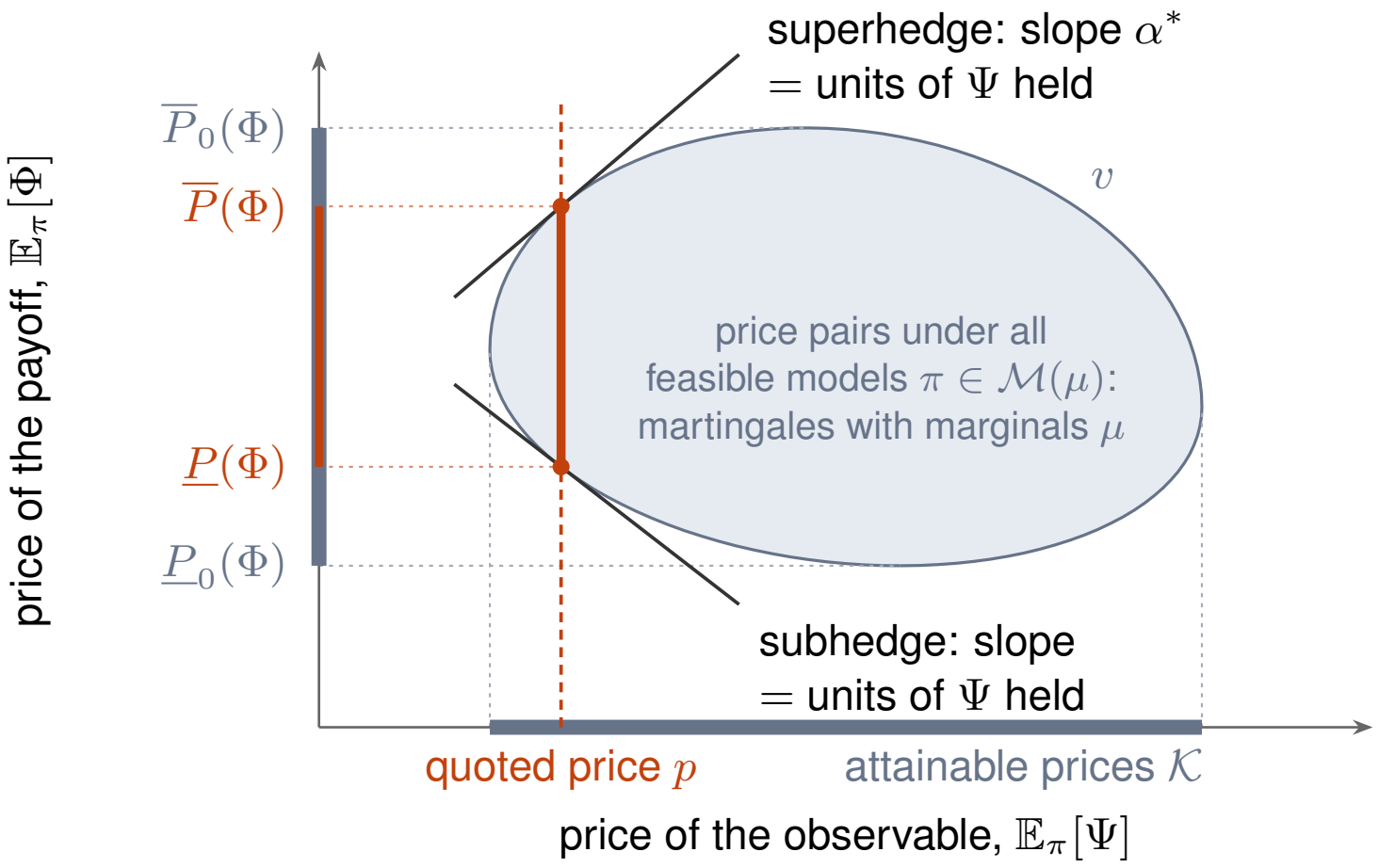
\begin{figure}[htbp]
\centering
\begin{tikzpicture}[paperfig]
  \sffamily
  \fill[margFill] (1.200,2.650) -- (1.203,2.741) -- (1.214,2.832) -- (1.231,2.921) -- (1.255,3.009) -- (1.285,3.096) -- (1.322,3.181) -- (1.366,3.264) -- (1.416,3.344) -- (1.472,3.423) -- (1.535,3.498) -- (1.603,3.571) -- (1.677,3.640) -- (1.757,3.707) -- (1.842,3.770) -- (1.932,3.829) -- (2.027,3.884) -- (2.127,3.936) -- (2.231,3.983) -- (2.338,4.027) -- (2.450,4.066) -- (2.565,4.100) -- (2.683,4.130) -- (2.804,4.155) -- (2.927,4.176) -- (3.053,4.192) -- (3.180,4.203) -- (3.309,4.210) -- (3.439,4.211) -- (3.569,4.208) -- (3.700,4.200) -- (3.831,4.187) -- (3.961,4.170) -- (4.091,4.147) -- (4.220,4.120) -- (4.347,4.089) -- (4.473,4.053) -- (4.596,4.012) -- (4.717,3.967) -- (4.835,3.918) -- (4.950,3.866) -- (5.062,3.809) -- (5.169,3.748) -- (5.273,3.684) -- (5.373,3.617) -- (5.468,3.546) -- (5.558,3.472) -- (5.643,3.396) -- (5.723,3.317) -- (5.797,3.235) -- (5.865,3.152) -- (5.928,3.066) -- (5.984,2.979) -- (6.034,2.890) -- (6.078,2.801) -- (6.115,2.710) -- (6.145,2.618) -- (6.169,2.526) -- (6.186,2.434) -- (6.197,2.342) -- (6.200,2.250) -- (6.197,2.182) -- (6.186,2.115) -- (6.169,2.049) -- (6.145,1.984) -- (6.115,1.920) -- (6.078,1.858) -- (6.034,1.797) -- (5.984,1.739) -- (5.928,1.682) -- (5.865,1.627) -- (5.797,1.574) -- (5.723,1.524) -- (5.643,1.476) -- (5.558,1.432) -- (5.468,1.389) -- (5.373,1.350) -- (5.273,1.314) -- (5.169,1.281) -- (5.062,1.251) -- (4.950,1.224) -- (4.835,1.201) -- (4.717,1.181) -- (4.596,1.165) -- (4.473,1.152) -- (4.347,1.143) -- (4.220,1.137) -- (4.091,1.135) -- (3.961,1.136) -- (3.831,1.141) -- (3.700,1.150) -- (3.569,1.162) -- (3.439,1.178) -- (3.309,1.197) -- (3.180,1.220) -- (3.053,1.246) -- (2.927,1.275) -- (2.804,1.308) -- (2.683,1.344) -- (2.565,1.382) -- (2.450,1.424) -- (2.338,1.469) -- (2.231,1.516) -- (2.127,1.566) -- (2.027,1.618) -- (1.932,1.672) -- (1.842,1.729) -- (1.757,1.787) -- (1.677,1.848) -- (1.603,1.910) -- (1.535,1.973) -- (1.472,2.038) -- (1.416,2.104) -- (1.366,2.171) -- (1.322,2.238) -- (1.285,2.307) -- (1.255,2.375) -- (1.231,2.444) -- (1.214,2.513) -- (1.203,2.582) -- cycle;
  \draw[margLine, line width=0.6pt] (1.200,2.650) -- (1.203,2.741) -- (1.214,2.832) -- (1.231,2.921) -- (1.255,3.009) -- (1.285,3.096) -- (1.322,3.181) -- (1.366,3.264) -- (1.416,3.344) -- (1.472,3.423) -- (1.535,3.498) -- (1.603,3.571) -- (1.677,3.640) -- (1.757,3.707) -- (1.842,3.770) -- (1.932,3.829) -- (2.027,3.884) -- (2.127,3.936) -- (2.231,3.983) -- (2.338,4.027) -- (2.450,4.066) -- (2.565,4.100) -- (2.683,4.130) -- (2.804,4.155) -- (2.927,4.176) -- (3.053,4.192) -- (3.180,4.203) -- (3.309,4.210) -- (3.439,4.211) -- (3.569,4.208) -- (3.700,4.200) -- (3.831,4.187) -- (3.961,4.170) -- (4.091,4.147) -- (4.220,4.120) -- (4.347,4.089) -- (4.473,4.053) -- (4.596,4.012) -- (4.717,3.967) -- (4.835,3.918) -- (4.950,3.866) -- (5.062,3.809) -- (5.169,3.748) -- (5.273,3.684) -- (5.373,3.617) -- (5.468,3.546) -- (5.558,3.472) -- (5.643,3.396) -- (5.723,3.317) -- (5.797,3.235) -- (5.865,3.152) -- (5.928,3.066) -- (5.984,2.979) -- (6.034,2.890) -- (6.078,2.801) -- (6.115,2.710) -- (6.145,2.618) -- (6.169,2.526) -- (6.186,2.434) -- (6.197,2.342) -- (6.200,2.250) -- (6.197,2.182) -- (6.186,2.115) -- (6.169,2.049) -- (6.145,1.984) -- (6.115,1.920) -- (6.078,1.858) -- (6.034,1.797) -- (5.984,1.739) -- (5.928,1.682) -- (5.865,1.627) -- (5.797,1.574) -- (5.723,1.524) -- (5.643,1.476) -- (5.558,1.432) -- (5.468,1.389) -- (5.373,1.350) -- (5.273,1.314) -- (5.169,1.281) -- (5.062,1.251) -- (4.950,1.224) -- (4.835,1.201) -- (4.717,1.181) -- (4.596,1.165) -- (4.473,1.152) -- (4.347,1.143) -- (4.220,1.137) -- (4.091,1.135) -- (3.961,1.136) -- (3.831,1.141) -- (3.700,1.150) -- (3.569,1.162) -- (3.439,1.178) -- (3.309,1.197) -- (3.180,1.220) -- (3.053,1.246) -- (2.927,1.275) -- (2.804,1.308) -- (2.683,1.344) -- (2.565,1.382) -- (2.450,1.424) -- (2.338,1.469) -- (2.231,1.516) -- (2.127,1.566) -- (2.027,1.618) -- (1.932,1.672) -- (1.842,1.729) -- (1.757,1.787) -- (1.677,1.848) -- (1.603,1.910) -- (1.535,1.973) -- (1.472,2.038) -- (1.416,2.104) -- (1.366,2.171) -- (1.322,2.238) -- (1.285,2.307) -- (1.255,2.375) -- (1.231,2.444) -- (1.214,2.513) -- (1.203,2.582) -- cycle;
  \draw[guide, draw=margLine!60] (1.200,0.000) -- (1.200,2.650);
  \draw[guide, draw=margLine!60] (6.200,0.000) -- (6.200,2.250);
  \draw[guide, draw=margLine!60] (0.000,4.211) -- (3.416,4.211);
  \draw[guide, draw=margLine!60] (0.000,1.135) -- (4.080,1.135);
  \draw[guide, draw=refCol!60] (0.000,3.660) -- (1.700,3.660);
  \draw[guide, draw=refCol!60] (0.000,1.830) -- (1.700,1.830);
  \draw[axis, ->] (0.000,0.000) -- (7.400,0.000);
  \draw[axis, ->] (0.000,0.000) -- (0.000,4.750);
  \draw[margLine, line width=3pt] (1.200,0.000) -- (6.200,0.000);
  \draw[margLine, line width=3pt] (0.000,1.135) -- (0.000,4.211);
  \draw[refCol, line width=1.6pt] (0.000,1.830) -- (0.000,3.660);
  \draw[refCol, line width=0.7pt, dash pattern=on 2pt off 1.5pt] (1.700,0.000) -- (1.700,4.411);
  \draw[refCol, line width=1.8pt] (1.700,1.830) -- (1.700,3.660);
  \draw[black!80, line width=0.7pt] (0.950,3.020) -- (2.950,4.727);
  \draw[black!80, line width=0.7pt] (0.950,2.410) -- (2.950,0.863);
  \fill[refCol] (1.700,3.660) circle (1.7pt);
  \fill[refCol] (1.700,1.830) circle (1.7pt);
  \node[anchor=west, align=left] at (3.030,4.727) {superhedge: slope $\alpha^*$\\$=$ units of $\Psi$ held};
  \node[anchor=north west, align=left] at (2.970,0.843) {subhedge: slope\\$=$ units of $\Psi$ held};
  \node[align=center, small, text=margLine] at (3.950,2.430) {price pairs under all\\feasible models $\pi\in\cM(\mu)$:\\martingales with marginals $\mu$};
  \node[anchor=south west, text=margLine] at (5.300,3.667) {$v$};
  \node[anchor=north, text=refCol] at (1.700,-0.040) {quoted price $p$};
  \node[anchor=north, text=margLine] at (4.950,-0.040) {attainable prices $\cK$};
  \node[anchor=north] at (3.700,-0.500) {price of the observable, $\E_\pi[\Psi]$};
  \node[rotate=90, anchor=south] at (-1.750,2.375) {price of the payoff, $\E_\pi[\Phi]$};
  \node[anchor=east, text=margLine] at (-0.100,4.211) {$\overline P_0(\Phi)$};
  \node[anchor=east, text=refCol] at (-0.100,3.660) {$\overline P(\Phi)$};
  \node[anchor=east, text=refCol] at (-0.100,1.830) {$\underline P(\Phi)$};
  \node[anchor=east, text=margLine] at (-0.100,1.135) {$\underline P_0(\Phi)$};
\end{tikzpicture}
\caption{Schematic of \Cref{thm:augmented_duality} for a single observable.
The shaded set contains the price pairs $(\E_\pi[\Psi],\E_\pi[\Phi])$ of all feasible models $\pi\in\cM(\mu)$ and is convex because $\cM(\mu)$ is.
Its projections onto the axes are the attainable-price set $\cK$ and the marginals-only interval $[\underline P_0(\Phi),\overline P_0(\Phi)]$,
and its cut at the quoted price $p$ is the augmented interval $[\underline P(\Phi),\overline P(\Phi)]$.
Its upper boundary is the graph of $v(q)=\sup\{\E_\pi[\Phi]:\pi\in\cM(\mu),\ \E_\pi[\Psi]=q\}$, $q\in\cK$.
The line that supports the set at $(p,\overline P(\Phi))$ has slope $\alpha^*$, the observable position of the superhedge,
and the line that supports it at $(p,\underline P(\Phi))$ has the slope of the subhedge's position.
At an endpoint of $\cK$ the only supporting line can be vertical, as the dotted vertical lines are here, and then no optimal multiplier exists;
\Cref{ass:observable_cq} excludes this case by requiring $p\in\ri(\cK)$.
Blue-gray elements depend on the marginals alone, and vermilion elements also on the quoted price $p$.}
\label{fig:lens}
\end{figure}

For a single observable, \Cref{fig:lens} shows the geometry of \Cref{thm:augmented_duality}:
the price constraint cuts the convex set $\{(\E_\pi[\Psi],\E_\pi[\Phi]):\pi\in\cM(\mu)\}$ along the vertical line at $p$,
and an optimal multiplier is the slope of a line that supports this set at the upper end of the cut,
as in the proof of \Cref{lem:outer_duality}.

The multiplier $\alpha_\ell$ is a static position in the traded observable $\Psi_\ell$.  The marginal potentials retain their standard interpretation as static portfolios of single-name vanilla options.  If $K_{t,i,1},\ldots,K_{t,i,q_{t,i}}$ denote the quoted vanilla strikes for asset $i$ at date $t$, then the corresponding finite static basis contains payoffs such as $(x-K_{t,i,r})^+$, $r\in[q_{t,i}]$.  Under regularity, the spanning formula of Carr and Madan \cite{CarrMadan1998} expresses each one-dimensional potential in terms of cash, forwards, and a strip of calls or puts; see also \cite{BreedenLitzenberger1978}.

\subsection{Enlarged static space}

Under marginal constraints alone, the static payoff space is separable:
\begin{equation*}
    \cH_{\mathrm{sep}}
    :=
    \left\{
    f:\Omega\to\R:
    f(x)=\sum_{t=1}^N\sum_{i=1}^d f_{t,i}(x_{t,i})
    \right\}.
\end{equation*}
With observables, the static component belongs to
\begin{equation}
\label{eq:augmented_static_space}
    \widetilde{\cH}
    :=
    \cH_{\mathrm{sep}} + \operatorname{span}\{\Psi_1,\ldots,\Psi_m\}.
\end{equation}

\begin{proposition}[Strict enlargement by non-separable observables]
\label{prop:strict_enlargement}
If at least one observable $\Psi_\ell$ is not an element of $\cH_{\mathrm{sep}}$, then $\cH_{\mathrm{sep}}\subsetneq\widetilde{\cH}$.
In particular, for any fixed date $t$ and two assets $i\ne i'$, the path payoff
\begin{equation*}
    x\mapsto (\min(x_{t,i},x_{t,i'})-K)^+
\end{equation*}
is not in $\cH_{\mathrm{sep}}$.
\end{proposition}

\begin{proof}
The first statement follows from \eqref{eq:augmented_static_space}.  For the worst-of call, fix all coordinates except $(x_{t,i},x_{t,i'})$ and write $f(u,v)=(\min(u,v)-K)^+$.
Every separable sum has zero mixed difference on a rectangle, whereas for $b>a>\max(K,0)$,
\begin{equation*}
f(a,a)+f(b,b)-f(a,b)-f(b,a)=b-a>0.
\end{equation*}
Thus the payoff is not separable, for any real strike $K$.
\end{proof}

\subsection{Optimal multipliers and limiting hedges}

The numerical application uses discontinuous observables, including barrier indicators and discretely monitored knock-in/knock-out claims.  The relevant condition for dual attainment is that the discontinuity sets are null under every calibrated martingale measure.

\begin{definition}
\label{def:irreducibility}
Let $\mu\preceq_c\nu$ be probability measures on $\R$ with finite first moments.  The pair $(\mu,\nu)$ is irreducible \cite[Definition~2.2]{BNT2017} if
\begin{equation*}
    I:=\{x\in\R:u_\mu(x)<u_\nu(x)\}
\end{equation*}
is a connected interval and $\mu(I)=1$, where $u_\mu(x):=\int |x-y|\,\mu(dy)$ is the potential function.
\end{definition}

The decomposition of a pair in convex order into irreducible components goes back to \cite[Theorem~A.4]{BeiglboeckJuillet2016}.
Irreducibility gives the local $L^1$ bounds in \cite[Lemma~3.3]{CheLimSun2026} and the limiting static potentials in \cite[Proposition~3.2]{CheLimSun2026} used in its dual-attainment theorem \cite[Theorem~3.1]{CheLimSun2026}.

\begin{remark}[Admissibility of the reported observables]
\label{rem:reported_observable_admissibility}
The observables in \Cref{subsec:observable_family} satisfy the preceding admissibility requirements under the natural atomlessness condition at the monitored barrier levels.
For a contractual barrier $Y_{t,i}=B$, the corresponding hyperplane in martingale coordinates is $X_{t,i}=B/F_{t,i}$.
The fixed-maturity worst-of calls and the exchange option are continuous and dominated by a finite sum of single-asset payoffs, so their upper and lower semicontinuous envelopes coincide with the payoff itself.  The discretely monitored single-name up-and-out calls and down-and-in puts have discontinuities only on the relevant single-name barrier hyperplanes, while the worst-of knock-out and knock-in digitals have discontinuities only on finite unions of worst-of barrier hyperplanes.  The digitals are bounded, and the barrier calls and puts are dominated by single-asset vanilla payoffs, so the separable growth bound holds in each case.  Atomlessness is a property of the continuous option-implied marginals, not of the finite grid used later for computation: a discretization may place grid nodes at $0.60$ or $1.20$ without creating atoms in the underlying continuous marginal model.
\end{remark}

\begin{assumption}[Irreducibility of marginal sequences]
\label{ass:attainment}
For each asset $i$ and consecutive pair of dates, the marginal pair $(\mu_{t,i},\mu_{t+1,i})$ is irreducible in the sense of \Cref{def:irreducibility}.
\end{assumption}

\begin{theorem}[Optimal multiplier and limiting hedge]
\label{thm:dual_attainment}
Suppose \Cref{ass:regularity,ass:observable_cq,ass:attainment} hold.
There exist an optimal outer multiplier $\alpha^*\in\R^m$, potentials $\varphi^*_{t,i}:\R_+\to\R\cup\{+\infty\}$ finite $\mu_{t,i}$-almost surely, and finite measurable predictable strategies $h^*$ satisfying \eqref{eq:augmented_superhedge}.
There is a sequence $(\varphi^n,h^n)$ in the ordinary dual class of \Cref{thm:augmented_duality}, with the same $\alpha^*$, satisfying that inequality, such that $\varphi^n_{t,i}\to\varphi^*_{t,i}$ marginally almost surely and
\begin{equation}
\label{eq:attained_cost}
    \lim_{n\to\infty}
    \left(\sum_{t,i}\int \varphi^n_{t,i}\,d\mu_{t,i}+\alpha^*\cdot p\right)
    =\overline P(\Phi).
\end{equation}
Writing $H^*$ for the resulting total limiting hedge, $H^*\in L^1(\pi)$ for every $\pi\in\cM(\mu)$ and
\begin{equation}
\label{eq:limiting_hedge_expectation}
    \E_\pi[H^*]\le\overline P(\Phi)+\alpha^*\cdot(\E_\pi[\Psi]-p).
\end{equation}
Every primal optimizer is concentrated on the contact set $\{H^*=\Phi\}$.
\end{theorem}

The proof is given in \Cref{app:attainment}.
The limiting potentials need not belong to $L^1(\mu_{t,i})$, so \eqref{eq:attained_cost} is a limit of ordinary hedge costs, not a sum of possibly undefined marginal integrals of $\varphi^*$.
No attainment in the ordinary integrable-potential, bounded-strategy domain is asserted.

\section{Finite-Dimensional Sparse LP and Dual Certificates}
\label{sec:lp}

The computational problem replaces each marginal $\mu_{t,i}$ by a discrete law $\hat\mu_{t,i}$ on a finite support.  Let
\begin{equation*}
    \cX_{t,i}:=\{x_{t,i,k}:k\in[n_{t,i}]\},
    \qquad
    \hat\mu_{t,i}=\sum_{k=1}^{n_{t,i}} w_{t,i,k}\delta_{x_{t,i,k}}
\end{equation*}
denote the support and weights for asset $i$ at date $t$.  A joint path law is represented by a nonnegative tensor $\pi$ on the product grid $\prod_{t=1}^N\prod_{i=1}^d\cX_{t,i}$, flattened into a vector.
Linear-programming approximations of MOT obtained by discretizing the marginals, and their convergence, are studied in \cite{GuoObloj2019,EcksteinGuoLimObloj2021}, and Alfonsi, Corbetta and Jourdain \cite{AlfonsiCorbettaJourdain2019} construct discretizations that preserve the convex order.

For a payoff vector $c$ representing $\Phi$, the finite upper-bound LP maximizes $c^\top\pi$ over $\pi\ge0$ subject to marginal equalities, martingale constraints, and observable price constraints or bands; the lower bound replaces the maximum by a minimum.  After assembling all equality rows into $A_{\mathrm{eq}}\pi=b_{\mathrm{eq}}$ and all upper-bound inequality rows into $A_{\mathrm{ub}}\pi\le b_{\mathrm{ub}}$, the upper problem is
\begin{equation}
\label{eq:finite_lp_matrix}
    \max_{\pi\ge0}\ c^\top\pi
    \quad\text{subject to}\quad
    A_{\mathrm{eq}}\pi=b_{\mathrm{eq}},
    \qquad
    A_{\mathrm{ub}}\pi\le b_{\mathrm{ub}}.
\end{equation}

\subsection{Constraint blocks}

The marginal constraints require each one-dimensional projection of $\pi$ to equal the corresponding marginal weight:
\begin{equation*}
    \sum_{\mathbf{k}:k_{t,i}=k}\pi_{\mathbf{k}}=w_{t,i,k},
    \qquad t\in[N],\quad i\in[d],\quad k\in[n_{t,i}].
\end{equation*}
The martingale constraints are imposed as conditional mean constraints between consecutive dates.  Writing $\mathbf{k}_{1:t}$ for the complete vector of grid indices observed through date $t$, we impose the natural-filtration equalities
\begin{equation}
\label{eq:finite_full_history_martingale}
    \sum_{\mathbf{k}:\mathbf{k}_{1:t}=\mathbf{h}}
    \left(x_{t+1,i,k_{t+1,i}}-x_{t,i,k_{t,i}}\right)\pi_{\mathbf{k}}=0,
    \qquad
    \mathbf{h}\in\prod_{s=1}^{t}\prod_{i'=1}^{d}[n_{s,i'}],
\end{equation}
for every asset $i$ and transition $t\to t+1$, as exact equality rows.

For observables, with $\psi_\ell$ the vector representing $\Psi_\ell$, equality prices may be replaced by bid/ask or calibration bands:
\begin{equation*}
    p_\ell^-
    \le
    \psi_\ell^\top\pi
    \le
    p_\ell^+,
    \qquad \ell=1,\ldots,m.
\end{equation*}
Bands are essential when the observable prices are produced outside the transport grid, because exact attainability on the finite grid is not guaranteed.

\subsection{Dual extraction}

The LP is solved in primal-dual form.

\begin{proposition}[Finite-grid dual certificate]
\label{prop:finite_dual_certificate}
For the upper-bound LP \eqref{eq:finite_lp_matrix}, any dual-feasible pair $(\eta,\zeta)$ satisfying
\begin{equation*}
    A_{\mathrm{eq}}^\top\eta+A_{\mathrm{ub}}^\top\zeta\ge c,
    \qquad \zeta\ge0,
\end{equation*}
defines a discrete superhedge on every grid path.  Its cost is $b_{\mathrm{eq}}^\top\eta+b_{\mathrm{ub}}^\top\zeta$, and weak duality gives
\begin{equation*}
    c^\top\pi\le b_{\mathrm{eq}}^\top\eta+b_{\mathrm{ub}}^\top\zeta
\end{equation*}
for every feasible grid law $\pi$.  At LP optimality, any dual-feasible pair whose cost equals the optimal value is an optimal finite-grid semi-static hedging certificate.  The same statement applied to $-c$ gives subhedging certificates for the lower bound.
\end{proposition}

The vector $\eta$ contains the equality-row duals: its marginal blocks are discrete static potentials $\varphi_{t,i,k}$, its martingale blocks are history-dependent dynamic positions $\Delta_{t,i,\mathbf{h}}$, where $\Delta_{t,i,\mathbf{h}}$ is the position held in asset $i$ from date $t$ to date $t+1$ after observing the complete grid history $\mathbf{h}$ through date $t$, and its blocks for observable prices imposed as equalities are static observable positions $\alpha_\ell$.  When observable rows carry two-sided bands, the corresponding components of $\zeta$ combine upper and lower row multipliers into net static observable positions, and the sign of each net multiplier identifies which side of the band is active.  Thus the finite-dimensional dual is the discrete counterpart of \Cref{thm:augmented_duality} and has the same financial structure as the continuous dual.

\section{Numerical Study: SPX/NDX Worst-of Autocallable}
\label{sec:numerics}

We price a worst-of autocallable on SPX and NDX with annual observation dates $T_1=1$, $T_2=2$, $T_3=3$, knock-out barrier $B_{\mathrm{KO}}=1.20$, knock-in barrier $B_{\mathrm{KI}}=0.60$, strike $K=1.00$, and annual coupon $8\%$.  Prices are reported in percent of notional.  The synthetic experiment works in forward-normalized coordinates on a grid with no node on the barriers or the strike; external marginals set only its volatility scales (\Cref{subsec:grid_consistent_diagnostic}).
The benchmark experiment uses risk-neutral marginals from an external benchmark pricing library for the 2026-05-15 market date.
Both experiments are reported on a grid with $n=100$ nodes per asset and date, and on coarser grids with $n=15$ to $n=70$ in \Cref{app:numerical_diagnostics}.  The synthetic grids cover $[0.40,2.40]$ and are shared by both assets and all dates; their cells have edges at $0.60$, $1.00$, $1.10$ and $1.20$, and each node is the midpoint of its cell.  Each benchmark grid is built separately for each marginal, also with no node on a barrier (\Cref{subsec:external_benchmark}).  Its nodes are forward-normalized levels $X_{t,i}$, asset levels divided by their benchmark forwards, and the martingale rows \eqref{eq:finite_full_history_martingale} act on them; the payoffs are evaluated at the spot-normalized levels $Y_{t,i}=F_{t,i}X_{t,i}$ in \eqref{eq:performance_normalization}, where $F_{t,i}$ is the benchmark forward of asset $i$ to $T_t$ in units of spot (\Cref{tab:benchmark_marginal_means}).

\begin{table}[ht]
\centering
\small
\caption{Benchmark grids: means of the spot-normalized discrete marginals, which are the benchmark forward levels $F_{t,i}$ in units of spot.  Every discrete marginal on every grid has exactly this mean, and its forward-normalized counterpart has mean one.}
\label{tab:benchmark_marginal_means}
\begin{tabular}{lcc}
\toprule
Marginal & Mean & Forward growth \\
\midrule
SPX $T_1$ & 1.0342 & 3.42\% \\
NDX $T_1$ & 1.0396 & 3.96\% \\
SPX $T_2$ & 1.0729 & 7.29\% \\
NDX $T_2$ & 1.0836 & 8.36\% \\
SPX $T_3$ & 1.1138 & 11.38\% \\
NDX $T_3$ & 1.1299 & 12.99\% \\
\bottomrule
\end{tabular}
\end{table}

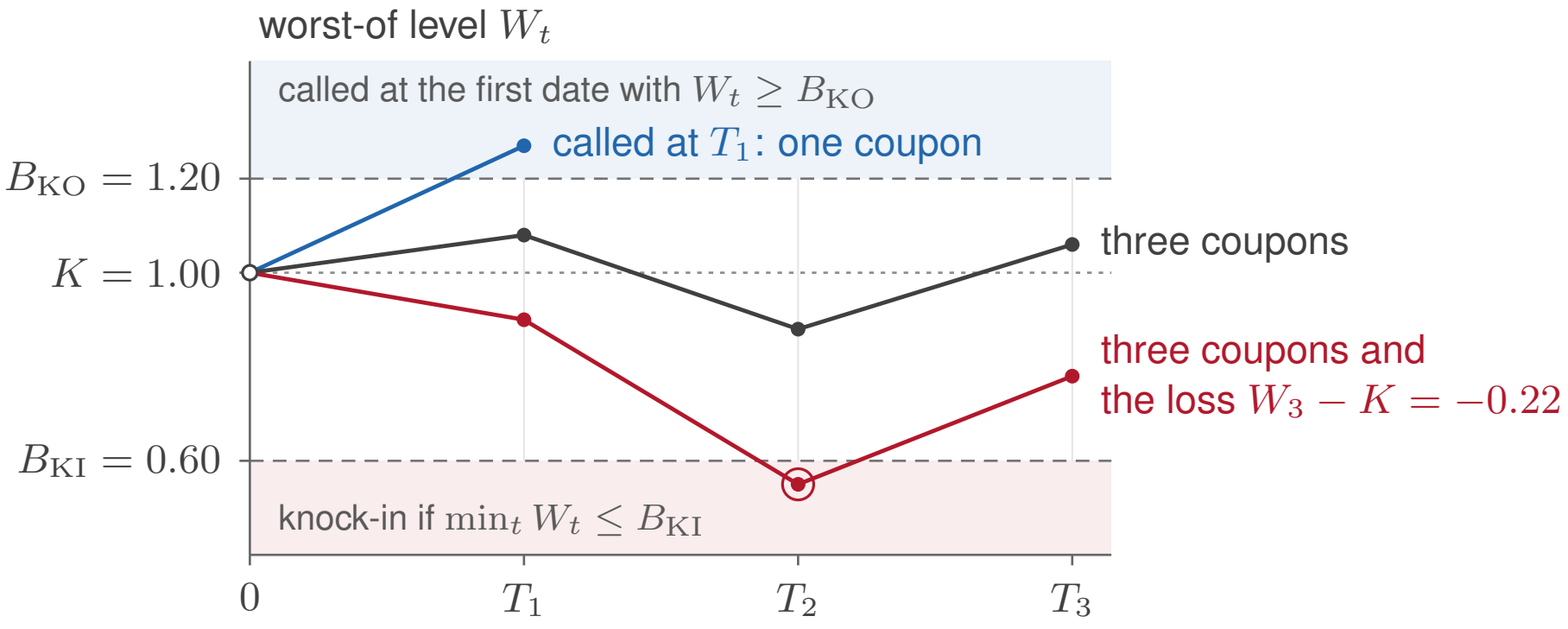
\begin{figure}[htbp]
\centering
\begin{tikzpicture}[paperfig]
  \sffamily
  \fill[longCol!8] (1.200,2.880) rectangle (7.800,3.780);
  \fill[shortCol!8] (1.200,0.000) rectangle (7.800,0.720);
  \draw[gridline] (3.300,0.720) -- (3.300,2.880);
  \draw[gridline] (5.400,0.720) -- (5.400,2.880);
  \draw[gridline] (7.500,0.720) -- (7.500,2.880);
  \draw[black!55, dash pattern=on 3pt off 2pt] (1.200,2.880) -- (7.800,2.880);
  \draw[black!45, dash pattern=on 1pt off 1.5pt] (1.200,2.160) -- (7.800,2.160);
  \draw[black!55, dash pattern=on 3pt off 2pt] (1.200,0.720) -- (7.800,0.720);
  \draw[axis] (1.200,0.000) -- (7.800,0.000);
  \draw[axis] (1.200,0.000) -- (1.200,3.780);
  \draw[axis] (1.120,2.880) -- (1.200,2.880);
  \node[anchor=east, text=black!75] at (1.100,2.880) {$B_{\mathrm{KO}}=1.20$};
  \draw[axis] (1.120,2.160) -- (1.200,2.160);
  \node[anchor=east, text=black!75] at (1.100,2.160) {$K=1.00$};
  \draw[axis] (1.120,0.720) -- (1.200,0.720);
  \node[anchor=east, text=black!75] at (1.100,0.720) {$B_{\mathrm{KI}}=0.60$};
  \draw[axis] (1.200,0.000) -- (1.200,-0.080);
  \node[anchor=north, text=black!75] at (1.200,-0.100) {$0$};
  \draw[axis] (3.300,0.000) -- (3.300,-0.080);
  \node[anchor=north, text=black!75] at (3.300,-0.100) {$T_1$};
  \draw[axis] (5.400,0.000) -- (5.400,-0.080);
  \node[anchor=north, text=black!75] at (5.400,-0.100) {$T_2$};
  \draw[axis] (7.500,0.000) -- (7.500,-0.080);
  \node[anchor=north, text=black!75] at (7.500,-0.100) {$T_3$};
  \node[anchor=south west, text=black!75] at (1.150,3.800) {worst-of level $W_t$};
  \node[anchor=west, small, text=black!65] at (1.300,3.546) {called at the first date with $W_t\ge B_{\mathrm{KO}}$};
  \node[anchor=west, small, text=black!65] at (1.300,0.270) {knock-in if $\min_t W_t\le B_{\mathrm{KI}}$};
  \draw[longCol, line width=0.9pt] (1.200,2.160) -- (3.300,3.132);
  \fill[longCol] (3.300,3.132) circle (1.6pt);
  \node[anchor=west, text=longCol] at (3.400,3.132) {called at $T_1$: one coupon};
  \draw[black!75, line width=0.9pt] (1.200,2.160) -- (3.300,2.448) -- (5.400,1.728) -- (7.500,2.376);
  \fill[black!75] (3.300,2.448) circle (1.6pt);
  \fill[black!75] (5.400,1.728) circle (1.6pt);
  \fill[black!75] (7.500,2.376) circle (1.6pt);
  \node[anchor=west, text=black!75] at (7.600,2.376) {three coupons};
  \draw[shortCol, line width=0.9pt] (1.200,2.160) -- (3.300,1.800) -- (5.400,0.540) -- (7.500,1.368);
  \fill[shortCol] (3.300,1.800) circle (1.6pt);
  \fill[shortCol] (5.400,0.540) circle (1.6pt);
  \fill[shortCol] (7.500,1.368) circle (1.6pt);
  \draw[shortCol, line width=0.6pt] (5.400,0.540) circle (3.4pt);
  \node[anchor=west, align=left, text=shortCol] at (7.600,1.368) {three coupons and\\the loss $W_3-K=-0.22$};
  \draw[black!75, fill=white, line width=0.6pt] (1.200,2.160) circle (1.6pt);
\end{tikzpicture}
\caption{The autocall \eqref{eq:autocall_payoff} along three illustrative paths of the worst-of level $W_t$, which enters the payoff only at $T_1$, $T_2$ and $T_3$.
The upper path reaches $B_{\mathrm{KO}}$ at $T_1$, so the note is called and pays one coupon.
The middle path stays between the barriers and pays a coupon on each of the three dates.
The lower path falls below $B_{\mathrm{KI}}$ at $T_2$ and is never called, so it pays three coupons and, at maturity, the negative amount $W_3-K$.
The worst-of knock-out and knock-in digitals of \Cref{subsec:observable_family} price the events $\{W_t\ge B_{\mathrm{KO}}\}$ and $\{W_t\le B_{\mathrm{KI}}\}$ of the shaded regions.}
\label{fig:autocall}
\end{figure}

Let $W_t=\min(Y_{t,\mathrm{SPX}},Y_{t,\mathrm{NDX}})$.
The note is still alive after the first date, after the second date and at maturity on the events
$S_1=\{W_1<B_{\mathrm{KO}}\}$,
$S_2=S_1\cap\{W_2<B_{\mathrm{KO}}\}$ and
$M_3=S_2\cap\{W_3<B_{\mathrm{KO}}\}$,
and it knocks in on
$I_{\mathrm{KI}}=\{\min(W_1,W_2,W_3)\le B_{\mathrm{KI}}\}$.
Both experiments price the same coupon-only autocall: principal-redemption cash flows are omitted, while coupon payments and the knock-in downside loss are retained.
\begin{equation}
\label{eq:autocall_payoff}
    \Phi(X)
    =
    \kappa\bigl(D_1+D_2\mathbf{1}_{S_1}+D_3\mathbf{1}_{S_2}\bigr)
    +D_3\min(W_3-K,0)\mathbf{1}_{M_3\cap I_{\mathrm{KI}}},
\end{equation}
with $\kappa=0.08$:
the note pays one coupon on each observation date on which it is still alive, the date it is called included,
and, if it is never called and knocks in on one of the three dates, the loss $\min(W_3-K,0)$ at maturity;
no principal is included.
\Cref{fig:autocall} shows the cash flows along three paths of $W$.
The synthetic experiment discounts at a flat rate of 1\%, $D_t=e^{-0.01T_t}$, and the benchmark experiment at the USD curve.

\begin{remark}[Continuous theory versus finite-grid payoff]
\label{rem:finite_grid_payoff_scope}
The autocall payoff in \eqref{eq:autocall_payoff} is bounded and has discontinuities only on finitely many monitored barrier hyperplanes.
It therefore satisfies \Cref{ass:regularity} when the corresponding continuous marginals have no atoms at these levels, even if the barrier convention does not make the payoff upper semicontinuous.
The continuous theorems also require the observable-price constraint qualification, and the limiting-hedge theorem requires irreducibility.
The numerical results below do not depend on these additional continuous-state conditions: once the payoff is evaluated on the finite product grid, it is a finite vector, and the reported bounds follow from finite-dimensional LP strong duality for the stated grid constraints.
\end{remark}

\subsection{Controlled synthetic experiment}
\label{subsec:grid_consistent_diagnostic}

A finite reference law is generated first, and every LP input is computed from it.  Each one-asset transition starts from a lognormal-shaped prior on the grid nodes and is corrected by a scalar exponential tilt so that its conditional mean equals the current node exactly; boundary nodes use the unique absorbing martingale row.
For the step of asset $i$ to $T_t$ from node $y$, the prior weight of node $x_k$ is proportional to the width of its cell times $\exp\bigl(-(\log(x_k/y)+\sigma_{t,i}^2/2)^2/(2\sigma_{t,i}^2)\bigr)$; the first step starts from $y=1$.
The scales come from a 20-node version of the benchmark library's marginals for the same market date, in forward-normalized coordinates: $\sum_{s\le t}\sigma_{s,i}^2$ equals $\E[(\log X_{t,i})^2]$ under the marginal of asset $i$ at $T_t$, which gives $\sigma_{t,\mathrm{SPX}}=0.2062$, $0.1431$, $0.1797$ and $\sigma_{t,\mathrm{NDX}}=0.2599$, $0.1499$, $0.1999$ for $t=1,2,3$.
At $n=100$, $\E[(\log X_{t,i})^2]$ under the synthetic marginals lies between 1.6\% and 5.1\% below its benchmark value.
The joint law is a Markov chain on the grid, so it satisfies the natural-filtration constraints \eqref{eq:finite_full_history_martingale}, which condition on the full history, because its one-step transitions do.  The two next-state marginals are coupled by
\begin{equation*}
    C^{t,\lambda}=(1-\lambda_t)C^\perp+\lambda_t C^\uparrow,
\end{equation*}
where $C^\perp$ and $C^\uparrow$ are the independence and comonotone couplings.  This mixture changes dependence while preserving every one-asset transition marginal.  We use constant per-step weights $\lambda=0.30,0.60,0.85,0.95$, labeled low, medium, high, and very-high.

From the reference law we compute the six one-dimensional marginals, the prices of the 30 observables of \Cref{subsec:observable_family}, and the autocall reference price.
At $n=100$ the robust LP imposes 600 marginal rows, 200{,}020{,}000 full-history martingale rows and 30 observable rows as exact equalities on $10^{12}$ paths.
The reference law is stored through its one-step transitions rather than over the paths; these have martingale residuals of at most $8.1\times10^{-15}$, and in every scenario the marginals of its joint laws agree with the marginals imposed in the LP to $8.5\times10^{-16}$.
The reference law is therefore an explicit feasibility certificate.

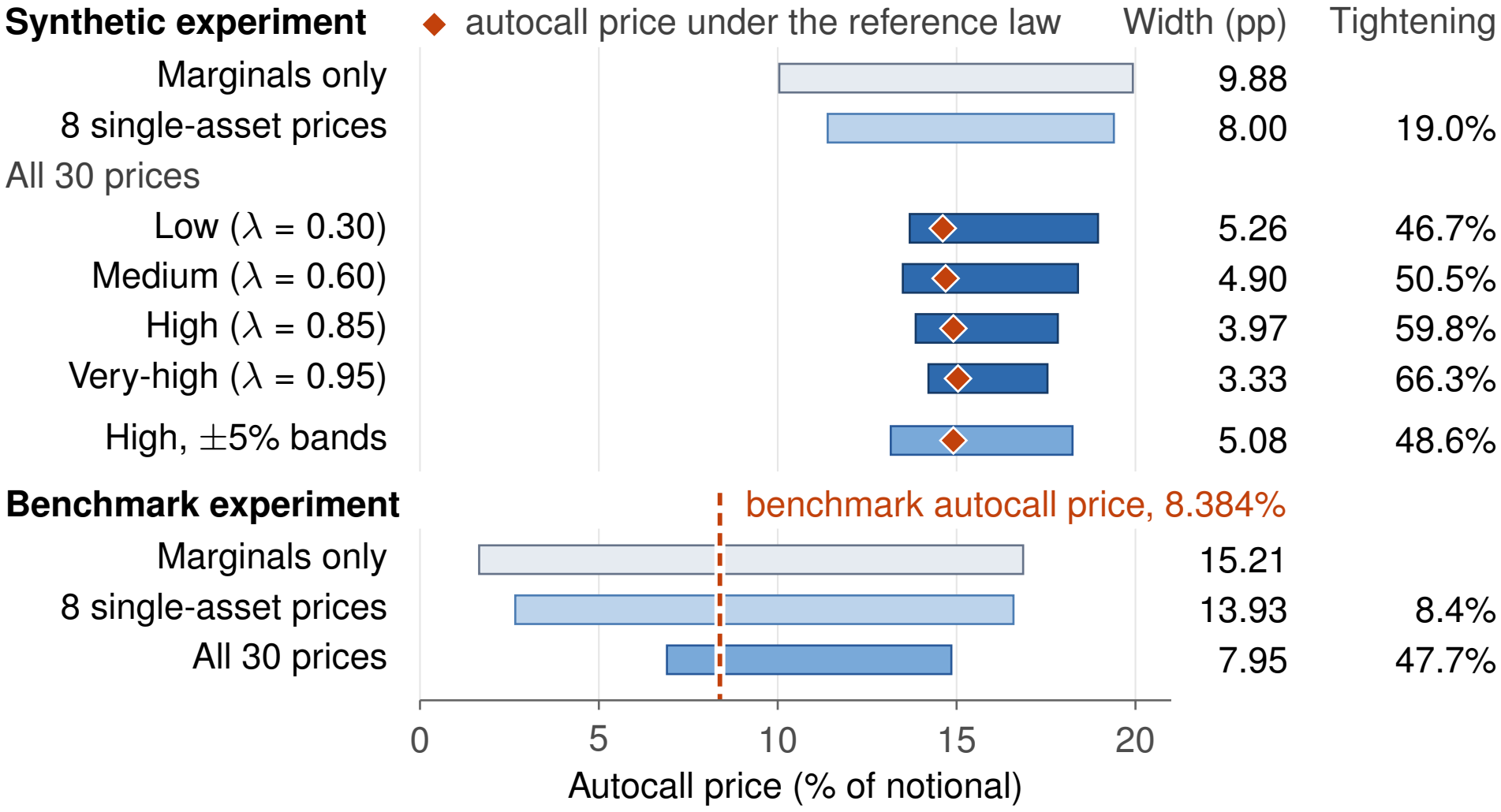
\begin{figure}[htbp]
\centering
\begin{tikzpicture}[paperfig]
  \sffamily\sansmath
  \draw[gridline] (3.600,-3.750) -- (3.600,-0.190);
  \draw[gridline] (3.600,-5.670) -- (3.600,-4.230);
  \draw[gridline] (5.100,-3.750) -- (5.100,-0.190);
  \draw[gridline] (5.100,-5.670) -- (5.100,-4.230);
  \draw[gridline] (6.600,-3.750) -- (6.600,-0.190);
  \draw[gridline] (6.600,-5.670) -- (6.600,-4.230);
  \draw[gridline] (8.100,-3.750) -- (8.100,-0.190);
  \draw[gridline] (8.100,-5.670) -- (8.100,-4.230);
  \draw[gridline] (9.600,-3.750) -- (9.600,-0.190);
  \draw[gridline] (9.600,-5.670) -- (9.600,-4.230);
  \draw[fill=margFill, draw=margLine] (6.613,-0.570) rectangle (9.578,-0.330);
  \draw[fill=singleFill, draw=singleLine] (7.019,-0.990) rectangle (9.419,-0.750);
  \draw[fill=exactFill, draw=exactLine] (7.707,-1.830) rectangle (9.286,-1.590);
  \draw[fill=exactFill, draw=exactLine] (7.649,-2.250) rectangle (9.118,-2.010);
  \draw[fill=exactFill, draw=exactLine] (7.757,-2.670) rectangle (8.949,-2.430);
  \draw[fill=exactFill, draw=exactLine] (7.864,-3.090) rectangle (8.862,-2.850);
  \draw[fill=bandFill, draw=bandLine] (7.548,-3.610) rectangle (9.072,-3.370);
  \draw[fill=margFill, draw=margLine] (4.096,-4.610) rectangle (8.658,-4.370);
  \draw[fill=singleFill, draw=singleLine] (4.399,-5.030) rectangle (8.577,-4.790);
  \draw[fill=bandFill, draw=bandLine] (5.671,-5.450) rectangle (8.056,-5.210);
  \draw[refhalo] (6.115,-3.930) -- (6.115,-5.670);
  \draw[ref] (6.115,-3.930) -- (6.115,-5.670);
  \node[refmark] at (7.984,-1.710) {};
  \node[refmark] at (8.008,-2.130) {};
  \node[refmark] at (8.073,-2.550) {};
  \node[refmark] at (8.112,-2.970) {};
  \node[refmark] at (8.073,-3.490) {};
  \node[anchor=east] at (3.450,-0.450) {Marginals only};
  \node[anchor=east] at (11.000,-0.450) {9.88};
  \node[anchor=east] at (3.450,-0.870) {8 single-asset prices};
  \node[anchor=east] at (11.000,-0.870) {8.00};
  \node[anchor=east] at (12.750,-0.870) {19.0\%};
  \node[anchor=east] at (3.450,-1.710) {Low ($\lambda=0.30$)};
  \node[anchor=east] at (11.000,-1.710) {5.26};
  \node[anchor=east] at (12.750,-1.710) {46.7\%};
  \node[anchor=east] at (3.450,-2.130) {Medium ($\lambda=0.60$)};
  \node[anchor=east] at (11.000,-2.130) {4.90};
  \node[anchor=east] at (12.750,-2.130) {50.5\%};
  \node[anchor=east] at (3.450,-2.550) {High ($\lambda=0.85$)};
  \node[anchor=east] at (11.000,-2.550) {3.97};
  \node[anchor=east] at (12.750,-2.550) {59.8\%};
  \node[anchor=east] at (3.450,-2.970) {Very-high ($\lambda=0.95$)};
  \node[anchor=east] at (11.000,-2.970) {3.33};
  \node[anchor=east] at (12.750,-2.970) {66.3\%};
  \node[anchor=east] at (3.450,-3.490) {High, $\pm5\%$ bands};
  \node[anchor=east] at (11.000,-3.490) {5.08};
  \node[anchor=east] at (12.750,-3.490) {48.6\%};
  \node[anchor=east] at (3.450,-4.490) {Marginals only};
  \node[anchor=east] at (11.000,-4.490) {15.21};
  \node[anchor=east] at (3.450,-4.910) {8 single-asset prices};
  \node[anchor=east] at (11.000,-4.910) {13.93};
  \node[anchor=east] at (12.750,-4.910) {8.4\%};
  \node[anchor=east] at (3.450,-5.330) {All 30 prices};
  \node[anchor=east] at (11.000,-5.330) {7.95};
  \node[anchor=east] at (12.750,-5.330) {47.7\%};
  \node[anchor=west, title] at (0.000,0.000) {Synthetic experiment};
  \node[anchor=east, text=black!75] at (11.000,0.000) {Width (pp)};
  \node[anchor=east, text=black!75] at (12.750,0.000) {Tightening};
  \node[refmark] at (3.720,0.000) {};
  \node[anchor=west, text=black!75] at (3.860,0.000) {autocall price under the reference law};
  \node[anchor=west, text=black!75] at (0.000,-1.290) {All 30 prices};
  \node[anchor=west, title] at (0.000,-4.050) {Benchmark experiment};
  \node[anchor=west, text=refCol] at (6.215,-4.050) {benchmark autocall price, 8.384\%};
  \draw[axis] (3.600,-5.670) -- (9.900,-5.670);
  \draw[axis] (3.600,-5.670) -- (3.600,-5.750);
  \node[anchor=north, text=black!70] at (3.600,-5.770) {0};
  \draw[axis] (5.100,-5.670) -- (5.100,-5.750);
  \node[anchor=north, text=black!70] at (5.100,-5.770) {5};
  \draw[axis] (6.600,-5.670) -- (6.600,-5.750);
  \node[anchor=north, text=black!70] at (6.600,-5.770) {10};
  \draw[axis] (8.100,-5.670) -- (8.100,-5.750);
  \node[anchor=north, text=black!70] at (8.100,-5.770) {15};
  \draw[axis] (9.600,-5.670) -- (9.600,-5.750);
  \node[anchor=north, text=black!70] at (9.600,-5.770) {20};
  \node[anchor=north] at (6.750,-6.150) {Autocall price (\% of notional)};
\end{tikzpicture}
\caption{Certified intervals for the autocall price on the grids with $n=100$ nodes per marginal, in percent of notional.
Each bar runs from the lower to the upper bound, and darker bars impose more observable prices.
In the synthetic experiment the rows low to very-high each impose all 30 prices exactly, computed under a reference law whose SPX--NDX dependence increases with $\lambda$, the weight of the comonotone coupling;
$\lambda$ is close to the terminal correlation of the log levels, and only the 22 two-asset prices change with it.
The last synthetic row imposes the high-scenario prices in $\pm5\%$ bands, and the benchmark experiment imposes all its prices in $\pm5\%$ bands.
Diamonds mark the autocall price under each scenario's reference law, and the dashed line marks the benchmark autocall price, which no linear program imposes;
every interval contains the price drawn on it.
The width is in percentage points, and the tightening is the reduction of the marginals-only width.}
\label{fig:intervals}
\end{figure}

\Cref{tab:expA_bounds} and \Cref{fig:intervals} report the $n=100$ intervals with the marginals only, with the eight single-asset barrier options, with all 30 exact prices in each scenario, and with the 30 high-scenario prices imposed as $\pm5\%$ bands.  Every endpoint is solver-optimal and carries a finite-grid dual certificate, and every scenario interval contains its reference price.

\begin{table}[ht]
\centering
\scriptsize
\setlength{\tabcolsep}{3.5pt}
\caption{Synthetic experiment: robust bounds on the grid with $n=100$ nodes per marginal.  The tightening is the reduction of the marginals-only width; the last row imposes each high-scenario price in a $\pm5\%$ band, with an absolute half-width floor of $10^{-4}$ of notional ($0.01$ percentage points).  Values are in percent of notional.}
\label{tab:expA_bounds}
\begin{tabular}{lrrrrrr}
\toprule
Case & Lower & Upper & Width & Tightening & Reference & Certified \\
\midrule
Marginals only & 10.0430 & 19.9267 & 9.8837 & --- & --- & yes \\
8 single-asset prices & 11.3951 & 19.3974 & 8.0022 & 19.0\% & --- & yes \\
Low ($\lambda=0.30$) & 13.6899 & 18.9542 & 5.2644 & 46.7\% & 14.6123 & yes \\
Medium ($\lambda=0.60$) & 13.4970 & 18.3928 & 4.8958 & 50.5\% & 14.6926 & yes \\
High ($\lambda=0.85$) & 13.8561 & 17.8301 & 3.9740 & 59.8\% & 14.9086 & yes \\
Very-high ($\lambda=0.95$) & 14.2117 & 17.5416 & 3.3298 & 66.3\% & 15.0396 & yes \\
\midrule
High, $\pm5\%$ bands & 13.1590 & 18.2413 & 5.0823 & 48.6\% & 14.9086 & yes \\
\bottomrule
\end{tabular}
\end{table}

The 30 exact prices reduce the $n=100$ width by 46.7\%, 50.5\%, 59.8\%, and 66.3\% in the low, medium, high, and very-high scenarios, so the tightening increases monotonically with dependence; the widths relative to the reference prices are 36.0\%, 33.3\%, 26.7\%, and 22.1\%.  The eight single-asset barrier options alone reduce the width by 19.0\%.  Imposed as $\pm5\%$ bands, the 30 high-scenario prices reduce it by 48.6\%, 81\% of the 59.8\% achieved by the exact prices; in $\pm2.5\%$ and $\pm1\%$ bands they reduce it by 54.1\% and 57.5\% (\Cref{app:grid_synthetic}).  Over the 14 bounds the worst strong-duality gap is $8.4\times10^{-11}$, the worst pathwise-dominance violation $1.5\times10^{-13}$ and the worst row violation $3.2\times10^{-14}$.  \Cref{tab:expA_alpha_positions} reports the associated observable positions.

\Cref{tab:expA_dependence} gives dependence diagnostics of the four reference laws at $n=100$.
\begin{table}[ht]
\centering
\small
\caption{Synthetic experiment: $n=100$ dependence diagnostics by scenario.  The autocall price and the terminal SPX/NDX correlation of log levels are evaluated under each scenario's reference law; KO and KI are the undiscounted probabilities of the worst-of events $\{W_3\ge B_{\mathrm{KO}}\}$ and $\{W_3\le B_{\mathrm{KI}}\}$.  Autocall prices are in percent of notional.}
\label{tab:expA_dependence}
\begin{tabular}{lrrrr}
\toprule
Scenario & Autocall price & Terminal correlation & KO & KI \\
\midrule
Low ($\lambda=0.30$) & 14.6123 & 0.2983 & 9.0293\% & 14.8518\% \\
Medium ($\lambda=0.60$) & 14.6926 & 0.5968 & 13.5942\% & 13.2753\% \\
High ($\lambda=0.85$) & 14.9086 & 0.8459 & 18.6148\% & 11.5366\% \\
Very-high ($\lambda=0.95$) & 15.0396 & 0.9456 & 21.0103\% & 10.7171\% \\
\bottomrule
\end{tabular}
\end{table}
As $\lambda$ increases, the terminal correlation, the knock-out probability and the autocall reference price rise monotonically, while the knock-in probability falls; the one-dimensional marginals are the same in every scenario.  The reference prices depend on the grid, and \Cref{app:numerical_diagnostics} reports how the bounds and the tightening change from $n=15$ to $n=100$.

\subsection{External benchmark experiment}
\label{subsec:external_benchmark}

The benchmark experiment tests OA-MOT against an external benchmark.
The observable exotics trade over the counter, and quotes are available from brokers.
All of its inputs come from an independent benchmark pricing library for the 2026-05-15 market date:
risk-neutral densities of SPX and NDX at the three observation dates on 100 nodes each, with means equal to the library's forwards;
prices for the 30 observables of \Cref{subsec:observable_family};
and the autocall price, $8.3840\%$ of notional, which no LP imposes; we call it the benchmark autocall price.
It is a Monte Carlo estimate from $10^6$ paths with a standard error of $0.045$ percentage points.
The single-name barrier instruments are priced by one-dimensional local-volatility finite differences and the worst-of digitals by local-volatility Monte Carlo with $2\times10^5$ paths.
The 30 observable prices are model outputs rather than executable broker quotes;
each is a single value, so we impose it with a declared band (\Cref{subsec:observable_bands}).
The benchmark autocall price uses discrete knock-out and knock-in monitoring on $T_1$, $T_2$ and $T_3$,
the convention a three-date grid represents exactly,
so it is directly comparable with the grid bounds.
Unlike in the synthetic experiment, these prices are produced independently of the finite transport grid.
The question is whether they tighten the certified OA-MOT bounds while the resulting interval still contains the benchmark autocall price.

\subsubsection{Barrier-aware discrete marginals}

The discrete marginals must admit exact martingale equalities,
and they must not put nodes on the barriers:
a node on a barrier places its whole mass on one side of the payoff discontinuity,
and several barrier prices then become unattainable on the grid.
We therefore coarsen each 100-node density separately.
Each node mass is spread uniformly over its cell,
which moves the mean of the density by up to $0.21\%$ of the forward,
so the support is first scaled by the factor that makes the forward the mean of the spread density.
The line is then cut at the contractual levels $0.60$, $1.00$, $1.05$, $1.10$ and $1.20$ times spot and at the end nodes;
the heaviest cell is split at its median until $n$ cells remain;
and each cell's mass is placed at its conditional mean.
Each coarse marginal therefore has the forward as its mean,
a single-date payoff that is affine on every cell keeps its value under the spread density,
no node lies on a contractual level (the closest lies $0.0013$ away at $n=100$),
and every marginal has at least three nodes strictly inside $(K,B_{\mathrm{KO}})$;
without a node there, the up-and-out call of that asset and date would price at exactly zero.

The coarse masses are used without correction:
the correction that would make the mass and the forward-normalized mean of each marginal exact
while preserving every interior call price of the coarse marginal
moves no node mass by more than $4.8\times10^{-14}$,
and consecutive marginals are already in convex order.
A constructed grid law satisfies every marginal and full-history martingale row to $2.9\times10^{-16}$,
so the marginals-only problem is feasible without a martingale tolerance, and none is used.
The law couples the two $T_1$ marginals independently
and moves each asset to the next date with its own transition kernel,
the row-normalized solution of a feasibility LP for a martingale coupling of that asset's consecutive marginals;
since each kernel depends only on the current node of its own asset,
the conditional mean of each asset given the full history is its current node.
At $n=100$ the full path formulation has $100^6=10^{12}$ columns and $200{,}020{,}000$ full-history martingale rows.

\subsubsection{Observable bands and finite-grid attainability}
\label{subsec:observable_bands}

Each imposed benchmark price $p$ becomes a declared band $[0.95\,p,1.05\,p]$:
an allowance for numerical and finite-grid error, not a market spread.
Its relative half-width is the smallest whole percentage that the coarsest grid, with $n=15$, admits:
no uniform band narrower than $4.54\%$ is feasible there (\Cref{app:grid_benchmark}).
Before a band is imposed, we compute an outer bound for the instrument's attainable price on the grid.
Each outer bound is computed exactly in a relaxation restricted to the dates and assets on which the payoff depends:
a coupling of one date's two marginals for single-date cross-asset payoffs,
and a one-asset martingale transport problem for single-name path payoffs.
It therefore contains the corresponding full-history finite-grid attainable range,
so a band side outside it cannot bind,
and a band disjoint from it is infeasible.

\begin{figure}[t]
\centering
\begin{tikzpicture}[paperfig]
  \sffamily\sansmath
  \draw[gridline] (3.000,-10.140) -- (3.000,-0.180);
  \draw[gridline] (5.425,-10.140) -- (5.425,-0.180);
  \draw[gridline] (7.850,-10.140) -- (7.850,-0.180);
  \draw[gridline] (10.275,-10.140) -- (10.275,-0.180);
  \draw[fill=margFill, draw=margLine] (3.559,-0.480) rectangle (8.381,-0.320);
  \draw[fill=margFill, draw=margLine] (3.607,-0.780) rectangle (8.334,-0.620);
  \draw[fill=margFill, draw=margLine] (3.658,-1.080) rectangle (8.285,-0.920);
  \draw[fill=margFill, draw=margLine] (3.059,-1.380) rectangle (8.485,-1.220);
  \draw[fill=margFill, draw=margLine] (3.250,-1.680) rectangle (8.397,-1.520);
  \draw[fill=margFill, draw=margLine] (3.384,-1.980) rectangle (8.323,-1.820);
  \draw[fill=margFill, draw=margLine] (3.000,-2.280) rectangle (8.517,-2.120);
  \draw[fill=margFill, draw=margLine] (3.015,-2.580) rectangle (8.460,-2.420);
  \draw[fill=margFill, draw=margLine] (3.145,-2.880) rectangle (8.363,-2.720);
  \draw[fill=margFill, draw=margLine] (3.000,-3.180) rectangle (8.771,-3.020);
  \draw[fill=margFill, draw=margLine] (3.000,-3.480) rectangle (8.460,-3.320);
  \draw[fill=margFill, draw=margLine] (3.000,-3.780) rectangle (8.414,-3.620);
  \draw[fill=margFill, draw=margLine] (4.137,-4.500) rectangle (9.257,-4.340);
  \draw[fill=margFill, draw=margLine] (3.000,-4.800) rectangle (11.295,-4.640);
  \draw[fill=margFill, draw=margLine] (5.955,-5.400) rectangle (8.522,-5.240);
  \draw[fill=margFill, draw=margLine] (3.097,-5.700) rectangle (10.155,-5.540);
  \draw[fill=margFill, draw=margLine] (7.441,-6.120) rectangle (8.764,-5.960);
  \draw[fill=margFill, draw=margLine] (7.447,-6.420) rectangle (8.782,-6.260);
  \draw[fill=margFill, draw=margLine] (3.000,-6.840) rectangle (8.354,-6.680);
  \draw[fill=margFill, draw=margLine] (3.000,-7.140) rectangle (8.570,-6.980);
  \draw[fill=margFill, draw=margLine] (3.000,-7.440) rectangle (8.477,-7.280);
  \draw[fill=margFill, draw=margLine] (3.000,-7.860) rectangle (8.512,-7.700);
  \draw[fill=margFill, draw=margLine] (3.415,-8.160) rectangle (8.268,-8.000);
  \draw[fill=margFill, draw=margLine] (4.229,-8.460) rectangle (8.141,-8.300);
  \draw[fill=margFill, draw=margLine] (7.643,-8.880) rectangle (10.622,-8.720);
  \draw[fill=margFill, draw=margLine] (7.584,-9.180) rectangle (10.790,-9.020);
  \draw[fill=margFill, draw=margLine] (7.600,-9.480) rectangle (10.952,-9.320);
  \draw[fill=margFill, draw=margLine] (5.818,-9.900) rectangle (11.730,-9.740);
  \draw[margLine, -{Stealth[length=3pt]}] (11.730,-9.820) -- (12.010,-9.820);
  \node[anchor=west, small, text=black!70] at (12.030,-9.820) {516\%};
  \fill[bandFill, fill opacity=0.5] (7.607,-9.990) rectangle (8.093,-0.180);
  \draw[refCol, line width=0.6pt] (7.850,-9.990) -- (7.850,-0.180);
  \node[anchor=east, small] at (2.850,-0.400) {WO call $1.00$, $T_1$};
  \node[anchor=east, small] at (2.850,-0.700) {WO call $1.00$, $T_2$};
  \node[anchor=east, small] at (2.850,-1.000) {WO call $1.00$, $T_3$};
  \node[anchor=east, small] at (2.850,-1.300) {WO call $1.05$, $T_1$};
  \node[anchor=east, small] at (2.850,-1.600) {WO call $1.05$, $T_2$};
  \node[anchor=east, small] at (2.850,-1.900) {WO call $1.05$, $T_3$};
  \node[anchor=east, small] at (2.850,-2.200) {WO call $1.10$, $T_1$};
  \node[anchor=east, small] at (2.850,-2.500) {WO call $1.10$, $T_2$};
  \node[anchor=east, small] at (2.850,-2.800) {WO call $1.10$, $T_3$};
  \node[anchor=east, small] at (2.850,-3.100) {WO call $1.20$, $T_1$};
  \node[anchor=east, small] at (2.850,-3.400) {WO call $1.20$, $T_2$};
  \node[anchor=east, small] at (2.850,-3.700) {WO call $1.20$, $T_3$};
  \node[anchor=east, small] at (2.850,-4.120) {NDX UO call, $T_1$};
  \fill[margLine] (7.871,-4.120) circle (1.5pt);
  \node[anchor=west, small, text=black!65] at (8.238,-4.120) {pinned};
  \node[anchor=east, small] at (2.850,-4.420) {NDX UO call, $T_2$};
  \node[anchor=east, small] at (2.850,-4.720) {NDX UO call, $T_3$};
  \node[anchor=east, small] at (2.850,-5.020) {SPX UO call, $T_1$};
  \fill[margLine] (7.855,-5.020) circle (1.5pt);
  \node[anchor=west, small, text=black!65] at (8.238,-5.020) {pinned};
  \node[anchor=east, small] at (2.850,-5.320) {SPX UO call, $T_2$};
  \node[anchor=east, small] at (2.850,-5.620) {SPX UO call, $T_3$};
  \node[anchor=east, small] at (2.850,-6.040) {NDX DI put, $T_3$};
  \node[anchor=east, small] at (2.850,-6.340) {SPX DI put, $T_3$};
  \node[anchor=east, small] at (2.850,-6.760) {WO KO digital, $T_1$};
  \node[anchor=east, small] at (2.850,-7.060) {WO KO digital, $T_2$};
  \node[anchor=east, small] at (2.850,-7.360) {WO KO digital, $T_3$};
  \node[anchor=east, small] at (2.850,-7.780) {WO digital $1.10$, $T_1$};
  \node[anchor=east, small] at (2.850,-8.080) {WO digital $1.10$, $T_2$};
  \node[anchor=east, small] at (2.850,-8.380) {WO digital $1.10$, $T_3$};
  \node[anchor=east, small] at (2.850,-8.800) {WO KI digital, $T_1$};
  \node[anchor=east, small] at (2.850,-9.100) {WO KI digital, $T_2$};
  \node[anchor=east, small] at (2.850,-9.400) {WO KI digital, $T_3$};
  \node[anchor=east, small] at (2.850,-9.820) {Exchange option, $T_3$};
  \node[anchor=south, text=black!75] at (7.850,-0.180) {benchmark price and its $\pm5\%$ band};
  \draw[axis] (3.000,-10.140) -- (11.730,-10.140);
  \draw[axis] (3.000,-10.140) -- (3.000,-10.220);
  \node[anchor=north, text=black!70] at (3.000,-10.240) {0\%};
  \draw[axis] (5.425,-10.140) -- (5.425,-10.220);
  \node[anchor=north, text=black!70] at (5.425,-10.240) {50\%};
  \draw[axis] (7.850,-10.140) -- (7.850,-10.220);
  \node[anchor=north, text=black!70] at (7.850,-10.240) {100\%};
  \draw[axis] (10.275,-10.140) -- (10.275,-10.220);
  \node[anchor=north, text=black!70] at (10.275,-10.240) {150\%};
  \node[anchor=north] at (7.365,-10.620) {Outer bound of the attainable price, in \% of the benchmark price};
\end{tikzpicture}
\caption{Benchmark experiment: outer bounds for the attainable prices of the 30 observables on the 100-node grid, computed before any band is imposed, in percent of each observable's benchmark price.
The shaded strip is the $\pm5\%$ band and the vertical line the benchmark price;
a band side outside the bar can never bind, because no martingale law with these marginals prices the instrument beyond it.
The two $T_1$ up-and-out calls are pinned by their $T_1$ marginals.
The bar of the exchange option is cut at 180\% and reaches 516\%.}
\label{fig:attainability}
\end{figure}
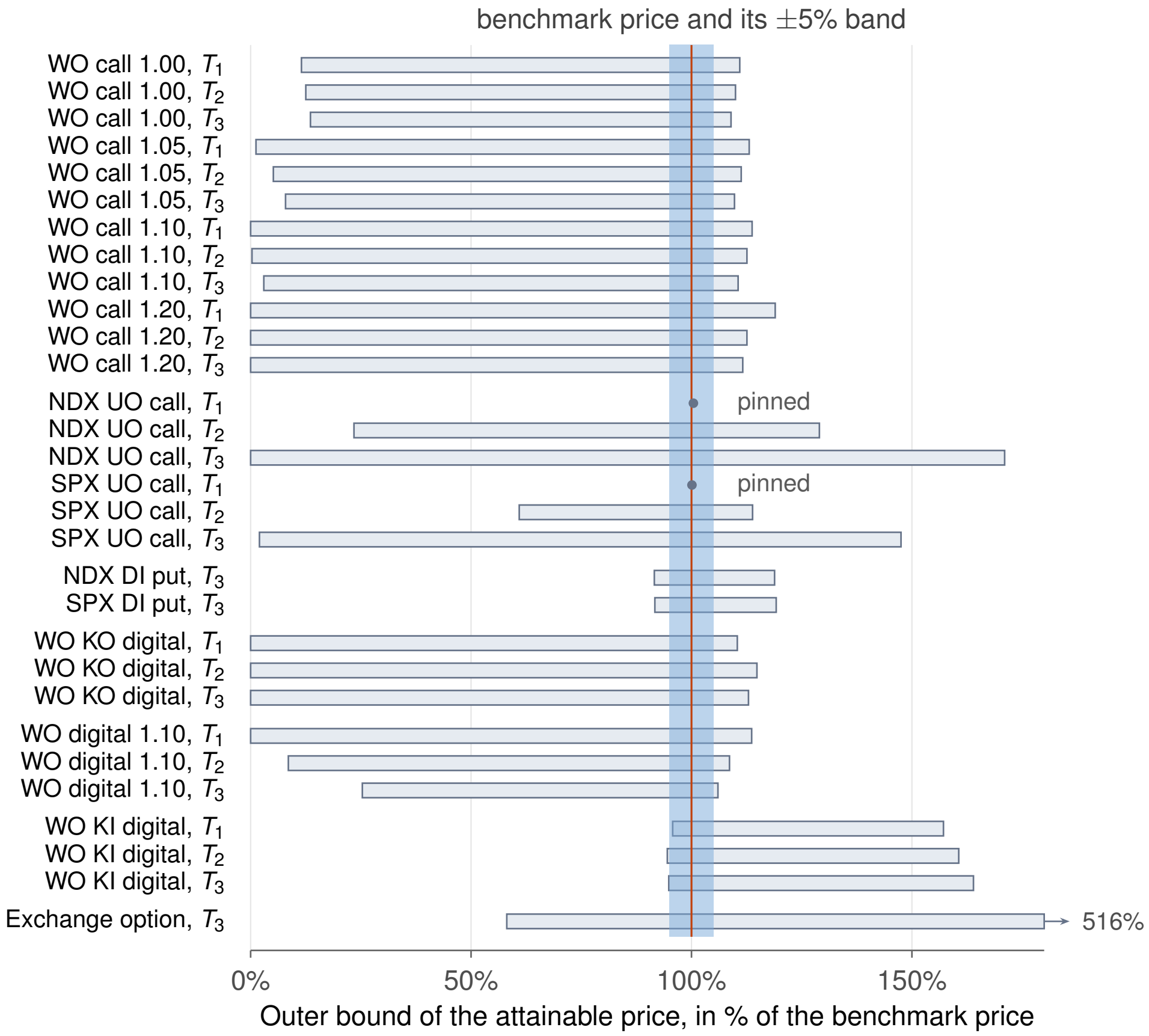

\Cref{tab:expB_observables} reports the outer bounds at $n=15$, $30$ and $100$,
and \Cref{fig:attainability} draws those at $n=100$ relative to the benchmark prices.
Two instruments are \emph{pinned}, meaning that the marginals determine their price:
the two $T_1$ up-and-out calls.
This is structural rather than numerical,
since a call struck at $1.00$ and knocked out at $1.20$ observed only at $T_1$ is a function of that date's level alone,
so the $T_1$ marginal already determines it.
Their benchmark prices lie $0.43\%$ (NDX) and $0.10\%$ (SPX) below the pinned values,
inside the bands,
and such an instrument cannot tighten the interval when its band contains the pinned value; a band excluding that value makes the augmented problem infeasible.
We keep them as a consistency check:
their pinned values depend only on the $T_1$ marginals and are the same on every grid,
so the two gaps measure how well the library's prices agree with the marginals built from its densities.
At $n=100$ every other benchmark price lies inside its outer bound,
and with $\pm5\%$ bands both band sides can bind for 27 of the 30 instruments;
on the coarser 15-node grid the SPX down-and-in put lies outside its outer bound (\Cref{app:numerical_diagnostics}).
The outer bounds also differ sharply in width relative to the price:
at $n=100$ they span at least $61\%$ of the benchmark price for every cross-asset instrument,
leaving substantial dependence uncertainty that a band may remove,
but at most $28\%$ of it for the down-and-in puts,
where only a correspondingly precise band can add information.
This ordering depends only on the payoff and the marginals and is therefore available before calibration, when instruments are selected.

\subsubsection{Certified bounds}

\Cref{tab:expB_augmented} and \Cref{fig:intervals} report the certified intervals on the 100-node grid for three cases:
the marginals only,
the marginals with the eight single-asset barrier prices (the up-and-out calls and the down-and-in puts),
and the marginals with all 30 prices.
Every endpoint is solver-optimal and carries a finite-grid hedge certificate,
with strong-duality gap at most $4.0\times10^{-11}$ and pathwise-dominance violation at most $1.6\times10^{-13}$ over all $100^6$ grid paths (\Cref{tab:expB_duality_gap}).

\begin{table}[htbp]
\centering
\small
\setlength{\tabcolsep}{4pt}
\caption{Benchmark experiment: certified bounds on the 100-node grid under exact full-history martingale conditioning, in percent of notional.  The tightening is the reduction of the marginals-only width.  The last column is the benchmark autocall price $8.3840\%$ minus the lower bound, in percentage points.}
\label{tab:expB_augmented}
\begin{tabular}{lrrrrr}
\toprule
Prices imposed & Lower & Upper & Width & Tightening & Benchmark $-$ lower \\
\midrule
Marginals only & 1.6539 & 16.8604 & 15.2065 & --- & $+6.73$ \\
8 single-asset prices & 2.6632 & 16.5901 & 13.9269 & 8.4\% & $+5.72$ \\
All 30 prices & 6.9041 & 14.8535 & 7.9495 & 47.7\% & $+1.48$ \\
\bottomrule
\end{tabular}
\end{table}

With all 30 prices the interval narrows by $47.7\%$, to $[6.9041\%,14.8535\%]$,
and it contains the benchmark autocall price $1.48$ percentage points above its lower bound.
The eight single-asset barrier prices narrow it by only $8.4\%$,
so the cross-asset prices carry most of the dependence information to which the autocall is exposed.
The intervals are nested, as the feasible sets are.
The constructed grid law satisfies the marginal and martingale constraints but not the price bands;
its autocall price, $9.1951\%$, lies inside the marginals-only interval, as the price of every feasible law must.

Coarser grids give narrower intervals (\Cref{tab:expB_grid_intervals} and \Cref{fig:grid_intervals}(b)):
from $n=15$ to $n=100$ the lower bounds fall by $1.15$ to $1.65$ percentage points and the upper bounds rise by $0.58$ to $0.76$,
and from $n=70$ to $n=100$ no bound moves by more than $0.03$ percentage points.
With all 30 prices the 15-node lower bound, $8.2886\%$, lies $0.10$ percentage points below the benchmark autocall price,
while the 20-node interval contains it $0.80$ percentage points above its lower bound.
The benchmark is inside every $\pm5\%$ interval, although the changes in the bounds show that grid resolution is part of the error budget of the bands.
Narrower bands tighten the interval further:
in $\pm2.5\%$ bands the 30 prices reduce the 100-node width by 56.5\%, and the interval still contains the benchmark autocall price,
while in $\pm1\%$ bands it excludes it on every grid from $n=20$ on.
At $n=100$ the $\pm1\%$ lower bound is $8.5716\%$,
$0.19$ percentage points above the benchmark autocall price, more than four times its standard error.
The 30 prices themselves can be met within $\pm1\%$.
At $n=100$, the certified interval contains a price within one standard error of the benchmark autocall price once the bands reach $\pm1.34\%$,
and the benchmark autocall price itself once they reach $\pm1.44\%$ (\Cref{tab:expB_autocall_bands}).
\Cref{app:grid_benchmark} discusses the implications for conservative quoting and potential statistical arbitrage when the observable bands represent executable broker bid and offer levels.

\section{Dual Hedges and Economic Interpretation}
\label{sec:dual_hedges}

Every reported LP endpoint comes with both a primal price and a dual hedge certificate.  The dual variables decompose into static vanilla strips, conditional dynamic positions, and observable positions.  For the synthetic experiment, \Cref{tab:expA_duality_gap,tab:expA_alpha_positions} report the $n=100$ certificates and observable positions.  For the benchmark experiment, \Cref{tab:expB_duality_gap,tab:expB_hedge} report the certificate residuals and the observable positions.  \Cref{fig:hedges} draws the observable positions of both experiments.

\begin{table}[htbp]
\centering
\footnotesize
\setlength{\tabcolsep}{3.5pt}
\caption{Benchmark experiment: certificate residuals of the six bounds on the 100-node grid.  ``Duality gap'' is the difference between the hedge cost and the value of the optimal law, ``Dominance'' the worst pathwise shortfall of the hedge against the target over all $100^6$ grid paths, and ``Row violation'' the worst violation of a marginal, martingale or price row by the optimal law.  ``Paths'' counts the grid paths with positive mass in that law.  All three residuals are below $10^{-9}$.}
\label{tab:expB_duality_gap}
\begin{tabular}{llrcccr}
\toprule
Prices imposed & Bound & Value & Duality gap & Dominance & Row violation & Paths \\
\midrule
Marginals only & Lower & 1.6539 & $1.5\times10^{-11}$ & $1.6\times10^{-13}$ & $3.6\times10^{-15}$ & 5{,}319 \\
Marginals only & Upper & 16.8604 & $1.2\times10^{-11}$ & $8.0\times10^{-14}$ & $7.6\times10^{-14}$ & 5{,}314 \\
8 single-asset prices & Lower & 2.6632 & $4.0\times10^{-11}$ & $1.2\times10^{-13}$ & $4.7\times10^{-13}$ & 5{,}346 \\
8 single-asset prices & Upper & 16.5901 & $1.6\times10^{-12}$ & $1.0\times10^{-13}$ & $6.5\times10^{-15}$ & 5{,}342 \\
All 30 prices & Lower & 6.9041 & $1.3\times10^{-11}$ & $1.4\times10^{-14}$ & $2.7\times10^{-14}$ & 5{,}423 \\
All 30 prices & Upper & 14.8535 & $3.5\times10^{-12}$ & $4.6\times10^{-14}$ & $9.7\times10^{-15}$ & 5{,}393 \\
\bottomrule
\end{tabular}
\end{table}

\begin{table}[htbp]
\centering
\small
\caption{Benchmark experiment: observable positions $\alpha$ with $|\alpha|>10^{-4}$ in the certificates with all 30 prices on the 100-node grid.  Positions are held in the subhedge for a lower bound and in the superhedge for an upper bound.}
\label{tab:expB_hedge}
\begin{tabular}{lrr}
\toprule
Instrument & Lower & Upper \\
\midrule
WO call $1.05$, $T_3$ & $-0.5619$ & --- \\
WO call $1.20$, $T_2$ & $+0.0679$ & --- \\
NDX UO call, $T_2$ & --- & $+0.2182$ \\
NDX UO call, $T_3$ & --- & $+0.6388$ \\
SPX UO call, $T_2$ & $+0.1784$ & $+0.0028$ \\
NDX DI put, $T_3$ & $-0.7525$ & $-1.0000$ \\
WO KO digital, $T_1$ & $-0.0907$ & $-0.0765$ \\
WO KO digital, $T_2$ & $-0.0180$ & $-0.0765$ \\
WO KI digital, $T_1$ & $-0.2720$ & --- \\
WO KI digital, $T_2$ & $-0.2636$ & --- \\
WO KI digital, $T_3$ & $-0.3869$ & --- \\
Exchange option, $T_3$ & $-0.5619$ & --- \\
\midrule
Active positions & 10 & 6 \\
\bottomrule
\end{tabular}
\end{table}

The observable component of the dual hedge identifies which benchmark-priced observables drive the tightening.
On the 100-node grid the superhedge with all 30 prices is short the NDX down-and-in put, its largest position at $-1.0000$,
long the NDX up-and-out calls at $T_2$ and $T_3$ ($+0.2182$ and $+0.6388$),
and short the $T_1$ and $T_2$ worst-of digitals at $1.20$ ($-0.0765$ each).
The subhedge is also short the NDX down-and-in put, its largest position at $-0.7525$,
short the three worst-of knock-in digitals, with the largest position at $T_3$ ($-0.3869$),
and short the exchange option and the $T_3$ worst-of call struck at $1.05$ in equal amounts ($-0.5619$ each).
Since $(Y_{\mathrm{SPX}}-Y_{\mathrm{NDX}})^+ + (W-K')^+ = (Y_{\mathrm{SPX}}-K') + (K'-W)^+$ at $T_3$ with $K'=1.05$,
these two positions amount to a short worst-of put struck at $1.05$, up to a forward position in SPX that the $T_3$ potential absorbs.
The lower bound is therefore set by the joint downside at $T_3$ and the probability that the worst-of falls below the knock-in barrier,
and the upper bound by the NDX downside, the NDX up-and-out calls and the joint probability of an early knock-out.
Neither 100-node benchmark certificate reports a position in the worst-of digitals at $1.10$ or any worst-of call other than the $T_2$ call struck at $1.20$ and the $T_3$ call struck at $1.05$.
On every coarser grid the superhedge also has the NDX down-and-in put at $-1.0000$ as its largest position
and holds $-0.0765$ of each of the $T_1$ and $T_2$ worst-of digitals at $1.20$.
The subhedges share the features above from $n=30$ on;
at $n=15$ and $20$ they hold neither the exchange option nor the worst-of call at $1.05$,
and their largest position is the $T_3$ worst-of knock-in digital (\Cref{tab:expB_grid_hedge}).
The sign of each position identifies the active side of its band:
a long position is valued at the upper edge in a superhedge and at the lower edge in a subhedge.

\begin{figure}[htbp]
\centering

\caption{Observable positions $\alpha$ in the certificates of the synthetic experiment with the 30 exact prices on the 100-node grid, by dependence scenario $\lambda$, and of the benchmark experiment with all 30 prices, by nodes per marginal $n$.
Positions are held in the subhedge for a lower bound and in the superhedge for an upper bound.
Blue cells are long and red cells short, and the color deepens with $|\alpha|$;
dots mark positions with $10^{-4}<|\alpha|<0.005$, and empty cells hold no position above $10^{-4}$.
Every certificate shown is short the NDX down-and-in put.
The asterisk marks an instrument whose price its $T_1$ marginal determines, so that its position is not identified.}
\label{fig:hedges}
\end{figure}

The reported hedge decompositions are optimal but need not be unique.  Constant shifts among same-date single-asset potentials and LP degeneracy can change the attribution between vanilla legs without changing the total certificate cost or pathwise validity, and the position in a pinned instrument, such as a $T_1$ up-and-out call, can move into the marginal potentials (\Cref{app:numerical_diagnostics}).  The tables should therefore be read as one solver-selected semi-static hedge certificate for each LP, with the active observable positions identifying the observable constraints that bind in that certificate.

\section{Scope of the Numerical Results}
\label{sec:numerical_scope}

Every numerical endpoint reported above is numerically optimal for its stated finite LP to the reported feasibility and duality tolerances.  It is reported only when the solver status is optimal and the strong-duality gap, the pathwise-dominance violation and the worst row violation are all below $10^{-9}$, and its row duals then give a super- or sub-hedging certificate on the grid at these tolerances.  In both experiments the marginal and full-history martingale constraints are exact equalities; the observable constraints are exact equalities in the synthetic experiment, except in its band variant, and two-sided bands in the benchmark experiment.  These finite-grid statements do not rely on the continuous theorem of \Cref{sec:duality}, which concerns exact marginal and observable constraints under the stated regularity assumptions (\Cref{rem:finite_grid_payoff_scope}).  The numerical bounds are therefore certificates for the stated finite problems, not a convergence theorem for all continuous-state models matching the same prices.

In the synthetic experiment the reference law is rebuilt on each grid, and both its price and the certified bounds change little between the largest grids (\Cref{app:numerical_diagnostics}).

The benchmark experiment covers one market date.
Its marginals are coarsened onto supports that admit an exact martingale, so each grid defines its own finite problem,
and every interval widens with each refinement from $n=15$ to $n=100$, though by little from $n=40$ on (\Cref{app:numerical_diagnostics}).
An external price can be compared with these bounds when it is produced under the same contract conventions,
as the benchmark autocall price is (\Cref{subsec:external_benchmark}).

A systematic convergence analysis under simultaneous refinement of the marginal discretizations and externally supplied observable bands is a separate problem.  In particular, naive grid refinement with fixed observable targets can destroy feasibility when the external prices are not exactly attainable on the new grid.
Even without observables, stability of MOT under perturbations of the marginals is known for two marginals on the real line \cite{BackhoffVeraguasPammer2022,Wiesel2023,NeufeldSester2021_Stability} and can fail for multidimensional marginals \cite{BrueckerhoffJuillet2022}; see \cite{BackhoffVeraguasBartlBeiglboeckEder2020} for the stability of multi-period hedging under perturbations of the model.

\section{Conclusion}
\label{sec:conclusion}

Finite observable augmentation provides a tractable way to incorporate cross-asset and barrier-sensitive observable price information into multi-period multi-asset MOT.  The additional constraints preserve convexity, enlarge the dual static hedge space beyond separable vanilla portfolios, and produce observable multipliers that are static positions in the observables.

In applications, the vanilla options and observables that define the constraints are also instruments a trading desk can hedge with,
so the certified interval and its hedges relate the model price of an exotic derivative to the market cost of hedging it.
A model price below the lower bound indicates that the pricing model may understate this cost,
which gives a dealer selling the product a reason to quote more conservatively (\Cref{app:grid_benchmark}).
More generally, the position of the model price in the interval,
together with the composition and cost of the sub- and superhedges,
helps to assess model risk, to size pricing adjustments and to identify trading opportunities.
We therefore see the framework as a complement to existing pricing models:
a market-informed tool for quoting, hedging and risk management of exotic derivatives.

The natural next step is to replace benchmark-generated observables with market quotes or executable broker levels, so that each band is a quoted bid-ask spread instead of a declared tolerance, and to develop discretization schemes that keep externally supplied observable prices attainable on the grid.

\clearpage
\appendix

\numberwithin{table}{section}
\numberwithin{figure}{section}

\renewcommand{\theHtable}{\thesection.\arabic{table}}
\renewcommand{\theHfigure}{\thesection.\arabic{figure}}
\renewcommand{\theHtheorem}{\thesection.\arabic{theorem}}
\renewcommand{\theHproposition}{\thesection.\arabic{proposition}}
\renewcommand{\theHcorollary}{\thesection.\arabic{corollary}}
\renewcommand{\theHlemma}{\thesection.\arabic{lemma}}
\renewcommand{\theHdefinition}{\thesection.\arabic{definition}}
\renewcommand{\theHassumption}{\thesection.\arabic{assumption}}
\renewcommand{\theHremark}{\thesection.\arabic{remark}}

\crefname{appendix}{Appendix}{Appendices}
\Crefname{appendix}{Appendix}{Appendices}
\crefalias{section}{appendix}
\crefalias{subsection}{appendix}

\makeatletter
\renewcommand{\@seccntformat}[1]{\csname appendixprefix@#1\endcsname\csname the#1\endcsname\quad}
\newcommand{\appendixprefix@section}{\appendixname\ }
\makeatother

\section{Proofs of Duality and Limiting-Hedge Attainment}
\label{app:attainment}

We first prove finite-dimensional outer duality, then pointwise MOT duality and the envelope argument needed for \Cref{thm:augmented_duality}.
Irreducibility is used only in the final application of the attainment construction of \cite{CheLimSun2026}.
Write $\Psi=(\Psi_1,\ldots,\Psi_m)$ and $\Phi_\alpha=\Phi-\alpha\cdot\Psi$.

\begin{lemma}[Outer duality]
\label{lem:outer_duality}
Under \Cref{ass:regularity,ass:observable_cq},
\begin{equation}
\label{eq:appendix_outer_dual}
    \overline P(\Phi)
    =
    \min_{\alpha\in\R^m}
    \left\{
        \sup_{\pi\in\cM(\mu)}\E_\pi[\Phi_\alpha]
        +
        \alpha\cdot p
    \right\}.
\end{equation}
This step uses only the uniform expectation bounds, convexity of $\cM(\mu)$, and $p\in\ri(\cK)$.
\end{lemma}

\begin{proof}
For $q\in\cK$, define
\begin{equation*}
v(q)=\sup\{\E_\pi[\Phi]:\pi\in\cM(\mu),\ \E_\pi[\Psi]=q\}.
\end{equation*}
Mixtures of approximately optimal laws show that $v$ is concave, and the growth bound makes $v$ finite and bounded on $\cK$.
Let $L=\operatorname{span}(\cK-p)$.
The hypograph $\{(q-p,r):q\in\cK,\ r\le v(q)\}$ is convex, has nonempty interior in $L\times\R$, and has $(0,v(p))$ on its boundary.
Indeed, a relative ball about $p$ and a uniform lower bound on $v$ give an interior point, whereas $(0,v(p)+\varepsilon)$ lies outside the hypograph for every $\varepsilon>0$.
Finite-dimensional supporting-hyperplane separation \cite{Rockafellar1970} gives a nonzero $(a,b)\in L\times\R$ such that
\begin{equation*}
a\cdot(q-p)+b(r-v(p))\le0\qquad(q\in\cK,\ r\le v(q)).
\end{equation*}
Downward closure in $r$ forces $b\ge0$.
If $b=0$, a relative ball about $p$ in $\cK$ forces $a=0$, a contradiction.
Thus $\alpha^*=-a/b$, extended by zero on $L^\perp$, satisfies
\begin{equation*}
v(q)\le v(p)+\alpha^*\cdot(q-p)\qquad(q\in\cK).
\end{equation*}
Substituting $q=\E_\pi[\Psi]$ shows that the outer objective at $\alpha^*$ is at most $v(p)=\overline P(\Phi)$.
Conversely, for every $\alpha$ and every $\pi\in\cM(\mu,p)$, $\E_\pi[\Phi_\alpha]+\alpha\cdot p=\E_\pi[\Phi]$.
Taking suprema proves the opposite inequality and \eqref{eq:appendix_outer_dual}.
The proof also covers $L=\{0\}$, with the zero multiplier.
\end{proof}

\begin{lemma}[Inner MOT duality]
\label{lem:mot_duality}
Suppose $\cM(\mu)$ is nonempty and $F:\Omega\to\R$ is upper semicontinuous with $|F|\le B$, where $B=1+\sum_{t,i}b_{t,i}$ and each $b_{t,i}$ is nonnegative, continuous, and in $L^1(\mu_{t,i})$.
Then $\sup_{\pi\in\cM(\mu)}\E_\pi[F]$ is attained and equals the infimum of $\sum_{t,i}\int\varphi_{t,i}\,d\mu_{t,i}$ over Borel integrable marginal potentials and bounded Borel predictable strategies satisfying $F\le\sum_{t,i}\varphi_{t,i}+(h\cdot x)_N$ on $\Omega$.
\end{lemma}

\begin{proof}
The set of couplings of the fixed scalar marginals is weakly compact.
The full-history martingale tests $h_{t,i}(\bar x_t)(x_{t+1,i}-x_{t,i})$, with $h_{t,i}$ bounded and continuous, have uniformly integrable absolute values by the fixed finite-first-moment marginals.
Their integrals are continuous on the coupling set, and these tests characterize the martingale property.
Thus $\cM(\mu)$ is closed and compact.
For upper semicontinuous $U$ with $|U|\le B$, the Portmanteau theorem \cite{Bil1999} applies to $U-B\le0$, and $\E_\pi[B]$ is constant over the coupling set.
Hence $\pi\mapsto\E_\pi[U]$ is upper semicontinuous; for continuous $U$, applying the same argument to $-U$ gives continuity.
This also proves primal attainment for $F$.

For continuous $F$, apply \cite[Theorem~2.1]{Zaev2015} on the $Nd$ scalar coordinate spaces with the linear subspace generated by $h_{t,i}(\bar x_t)(x_{t+1,i}-x_{t,i})$, where $h_{t,i}$ is bounded and continuous.
These tests have continuous separable integrable growth, as required there, because all scalar marginals have finite first moments.
Changing signs gives the claimed equality for continuous potentials and strategies.
Weak duality gives the same equality for the stated larger Borel domain, since bounded strategies have integrable zero-mean trading gains.

For general $F$, put $r=F-B\le0$.
There are bounded continuous functions $r_n\downarrow r$; for example,
\begin{equation*}
r_n(x)=\sup_{y\in\Omega}\{\max(r(y),-n)-n\lVert x-y\rVert\}.
\end{equation*}
These functions lie in $[-n,0]$, are $n$-Lipschitz, decrease with $n$, and converge pointwise to $r$ by upper semicontinuity.
Thus $F_n=B+r_n$ is continuous, $F_n\downarrow F$, and $|F_n|\le B$.
Let $P_n=\max_{\pi\in\cM(\mu)}\E_\pi[F_n]$, and choose maximizers $\pi_n$.
Along a weakly convergent subsequence $\pi_n\Rightarrow\pi$, for each fixed $k$,
\begin{equation*}
\lim_nP_n\le\lim_n\E_{\pi_n}[F_k]=\E_\pi[F_k].
\end{equation*}
Letting $k\to\infty$ gives $P_n\downarrow\max_{\rho\in\cM(\mu)}\E_\rho[F]$ by dominated convergence and $F_n\ge F$.
Every hedge of $F_n$ is a hedge of $F$, so its least hedge cost is at most $P_n$ for every $n$.
Weak duality supplies the reverse bound and proves the lemma.
\end{proof}

\begin{lemma}[Sign-compatible envelopes]
\label{lem:observable_envelopes}
Under \Cref{ass:regularity}, let $\overline\Phi$ be the upper semicontinuous envelope of $\Phi$, and let $\overline\Psi_\ell$ and $\underline\Psi_\ell$ be the upper and lower semicontinuous envelopes of each observable.
For $\alpha\in\R^m$, the payoff
\begin{equation}
\label{eq:regularized_payoff}
F_\alpha=\overline\Phi
-\sum_{\alpha_\ell>0}\alpha_\ell\underline\Psi_\ell
-\sum_{\alpha_\ell<0}\alpha_\ell\overline\Psi_\ell
\end{equation}
is finite, upper semicontinuous, and has continuous separable integrable growth.
It dominates $\Phi_\alpha$ everywhere and agrees with it almost surely under every $\pi\in\cM(\mu)$.
The map $\pi\mapsto\E_\pi[\Psi]$ is continuous on $\cM(\mu)$.
\end{lemma}

\begin{proof}
Continuous majorants let the growth inequalities pass to the upper and lower envelopes by taking local limits.
Each envelope agrees with the original function at its continuity points; also $\overline\Phi=\Phi$ whenever $\Phi$ is upper semicontinuous.
Every exceptional coordinate hyperplane has zero mass under every coupling of the scalar marginals.
The sign choice in \eqref{eq:regularized_payoff} gives upper semicontinuity and pointwise domination, and the inherited bounds give continuous separable integrable growth.
For each observable, the upper-envelope expectation is upper semicontinuous by the Portmanteau argument in \Cref{lem:mot_duality}; the lower-envelope expectation is lower semicontinuous by changing signs.
Both expectations equal the original observable expectation on $\cM(\mu)$, proving continuity.
\end{proof}

\begin{proof}[Proof of \Cref{thm:augmented_duality}]
For each $\alpha$, \Cref{lem:mot_duality,lem:observable_envelopes} give ordinary hedges of $F_\alpha$ with costs arbitrarily close to
$\sup_{\pi\in\cM(\mu)}\E_\pi[\Phi_\alpha]$.
They also dominate $\Phi_\alpha$ everywhere.
Conversely, integrating any ordinary hedge of $\Phi_\alpha$ gives weak duality, so its least cost equals this supremum.
Taking the infimum over $\alpha$ and applying \Cref{lem:outer_duality} proves \eqref{eq:augmented_dual}.
The observable expectation map is continuous, so $\cM(\mu,p)$ is closed inside the compact set $\cM(\mu)$.
The payoff expectation equals the upper-envelope expectation there and is upper semicontinuous, proving primal attainment.
\end{proof}

\begin{proof}[Proof of \Cref{thm:dual_attainment}]
Choose the multiplier $\alpha^*$ given by \Cref{lem:outer_duality}, and form $F_{\alpha^*}$ as in \Cref{lem:observable_envelopes}.
Apply \cite[Theorem~3.1 and Proposition~3.2]{CheLimSun2026} to the lower semicontinuous cost $-F_{\alpha^*}$, extended to $\R^{Nd}$ by coordinatewise positive parts.
This extension preserves semicontinuity and the continuous separable integrable growth bound.
After reversing signs, the construction gives approximating ordinary hedges $(\varphi^n,h^n)$, marginal almost-sure convergence $\varphi^n_{t,i}\to\varphi^*_{t,i}$, and a global limiting hedge
\begin{equation*}
K^*:=\sum_{t,i}\varphi^*_{t,i}+(h^*\cdot x)_N\ge F_{\alpha^*}.
\end{equation*}
The approximating costs converge to $\sup_{\pi\in\cM(\mu)}\E_\pi[F_{\alpha^*}]$.
The expectation estimate established in \cite[proof of Theorem~3.1, (7.25)]{CheLimSun2026}, for every calibrated martingale law, reads after the same sign reversal
\begin{equation*}
\E_\pi[K^*]\le
\liminf_{n\to\infty}\sum_{t,i}\int\varphi^n_{t,i}\,d\mu_{t,i}
=\sup_{\rho\in\cM(\mu)}\E_\rho[F_{\alpha^*}].
\end{equation*}
The lower bound by the integrable payoff $F_{\alpha^*}$ controls the negative part of $K^*$, and the finite upper expectation bound controls its positive part.
Hence $K^*\in L^1(\pi)$ for every $\pi\in\cM(\mu)$.
After the sign reversal, the source's extension of the limiting potentials by $-\infty$ on marginal-null sets becomes an extension by $+\infty$, so the superhedge is defined on all paths; no indeterminate sums arise.
Setting $H^*=K^*+\alpha^*\cdot\Psi$ proves the original pathwise inequality, \eqref{eq:attained_cost}, and \eqref{eq:limiting_hedge_expectation}, using \eqref{eq:appendix_outer_dual} and the equality of regularized expectations.
For every primal optimizer $\pi^*$,
\begin{equation*}
\overline P(\Phi)=\E_{\pi^*}[\Phi]\le\E_{\pi^*}[H^*]\le\overline P(\Phi).
\end{equation*}
The nonnegative integrable difference $H^*-\Phi$ therefore vanishes $\pi^*$-almost surely.
\end{proof}

\section{Implementation Details}
\label{app:implementation}

Both experiments are solved with the solver of \cite{ColGenMartingaleLaws2026},
which returns for each bound a grid law and a semi-static hedge.
The law and the hedge are then checked independently of the solver:
the law against every marginal, martingale and price row,
the hedge against the payoff on all $n^6$ grid paths,
and the cost of the hedge against the value of the law;
a bound is reported only when all three residuals are below $10^{-9}$
(\Cref{prop:finite_dual_certificate}).
These checks certify the reported finite-grid bounds at the stated numerical tolerance,
without relying on the correctness of the solver implementation.
\Cref{tab:experiment_configurations} summarizes the two experiment configurations,
and \Cref{tab:expA_duality_gap} gives the residuals of the synthetic experiment at $n=100$.

\begin{table}[ht]
\centering
\small
\caption{Configurations of the synthetic and the benchmark experiment.}
\label{tab:experiment_configurations}
\begin{tabularx}{\textwidth}{l>{\centering\arraybackslash}X>{\centering\arraybackslash}X}
\toprule
Feature & Synthetic & Benchmark \\
\midrule
Purpose & Exact-feasible dependence diagnostic & External tightening and benchmark comparison \\
Reference pricer & Finite exact martingale law & External benchmark library \\
Grid size & $15^6$ to $100^6$ paths & $15^6$ to $100^6$ paths \\
Observable count & 30 & 30 \\
Observable constraints & Exact equalities; $\pm5\%$ bands in one variant & $\pm5\%$ bands, attainability checked \\
Discounting & flat rate $1\%$ & USD curve \\
Coupon convention & coupon-only & coupon-only \\
Martingale conditioning & Full history, exact & Full history, exact \\
Solver & solver of \cite{ColGenMartingaleLaws2026} & solver of \cite{ColGenMartingaleLaws2026} \\
\bottomrule
\end{tabularx}
\end{table}

\begin{table}[ht]
\centering
\footnotesize
\setlength{\tabcolsep}{3.5pt}
\caption{Synthetic experiment: $n=100$ finite-grid certificate residuals.  ``Duality gap'' is the difference between the hedge cost and the value of the optimal law, ``Dominance'' the worst pathwise shortfall of the hedge against the target over all $100^6$ grid paths, and ``Row violation'' the worst violation of a marginal, martingale or price row by the optimal law.}
\label{tab:expA_duality_gap}
\begin{tabular}{llrrrr}
\toprule
Case & Bound & Value & Duality gap & Dominance & Row violation \\
\midrule
Marginals only & Lower & 10.0430 & $1.8\times10^{-11}$ & $1.5\times10^{-13}$ & $5.8\times10^{-15}$ \\
Marginals only & Upper & 19.9267 & $8.4\times10^{-11}$ & $2.8\times10^{-17}$ & $1.5\times10^{-14}$ \\
8 single-asset prices & Lower & 11.3951 & $2.4\times10^{-12}$ & $2.1\times10^{-14}$ & $1.7\times10^{-15}$ \\
8 single-asset prices & Upper & 19.3974 & $1.0\times10^{-11}$ & $8.3\times10^{-14}$ & $3.2\times10^{-14}$ \\
Low ($\lambda=0.30$) & Lower & 13.6899 & $6.4\times10^{-12}$ & $5.8\times10^{-14}$ & $2.2\times10^{-15}$ \\
Low ($\lambda=0.30$) & Upper & 18.9542 & $5.6\times10^{-12}$ & $9.7\times10^{-14}$ & $5.6\times10^{-15}$ \\
Medium ($\lambda=0.60$) & Lower & 13.4970 & $2.5\times10^{-11}$ & $5.7\times10^{-15}$ & $1.0\times10^{-14}$ \\
Medium ($\lambda=0.60$) & Upper & 18.3928 & $8.1\times10^{-11}$ & $5.0\times10^{-14}$ & $1.1\times10^{-14}$ \\
High ($\lambda=0.85$) & Lower & 13.8561 & $2.5\times10^{-11}$ & $2.8\times10^{-17}$ & $4.2\times10^{-15}$ \\
High ($\lambda=0.85$) & Upper & 17.8301 & $1.3\times10^{-11}$ & $1.4\times10^{-17}$ & $7.2\times10^{-15}$ \\
Very-high ($\lambda=0.95$) & Lower & 14.2117 & $3.1\times10^{-11}$ & $1.4\times10^{-16}$ & $5.8\times10^{-15}$ \\
Very-high ($\lambda=0.95$) & Upper & 17.5416 & $5.2\times10^{-12}$ & $3.9\times10^{-14}$ & $1.2\times10^{-14}$ \\
High, $\pm5\%$ bands & Lower & 13.1590 & $6.9\times10^{-12}$ & $4.2\times10^{-17}$ & $3.3\times10^{-15}$ \\
High, $\pm5\%$ bands & Upper & 18.2413 & $2.2\times10^{-11}$ & $1.7\times10^{-16}$ & $2.1\times10^{-14}$ \\
\bottomrule
\end{tabular}
\end{table}

The benchmark LPs have $n^6$ path variables, $10^{12}$ at $n=100$,
and $2(n^2+n^4)$ full-history martingale rows.
Two further checks use the repriced marginals of \Cref{app:numerical_diagnostics}.
At $n=15$ the full path formulation, with up to $201$ million stored nonzeros,
was rebuilt and every certificate was re-evaluated in it; all six have residuals below $10^{-9}$.
An independent solver, column generation over the path variables, certified four of the six bounds of the same 15-node problems,
both with the marginals only and both with all 30 prices,
and these agree with ours to $5.3\times10^{-14}$.

\section{Additional Numerical Diagnostics}
\label{app:numerical_diagnostics}

\subsection{Observable prices and positions in the synthetic experiment}

\begin{table}[ht]
\centering
\scriptsize
\setlength{\tabcolsep}{3pt}
\caption{Synthetic experiment: exact $n=100$ observable prices across dependence scenarios.  Values are in percent of notional.}
\label{tab:expA_observable_prices}
\begin{tabular}{lcccc}
\toprule
Observable & Low & Medium & High & Very-high \\
\midrule
WO call $1.00$, $T_1$ & 3.9316 & 5.6561 & 7.0932 & 7.6680 \\
WO call $1.00$, $T_2$ & 4.1236 & 6.1380 & 8.1330 & 9.0114 \\
WO call $1.00$, $T_3$ & 4.6427 & 6.9761 & 9.5830 & 10.8330 \\
SPX UO call, $T_1$ & 2.6661 & 2.6661 & 2.6661 & 2.6661 \\
SPX UO call, $T_2$ & 1.8492 & 1.8492 & 1.8492 & 1.8492 \\
SPX UO call, $T_3$ & 1.3076 & 1.3076 & 1.3076 & 1.3076 \\
NDX UO call, $T_1$ & 2.2886 & 2.2886 & 2.2886 & 2.2886 \\
NDX UO call, $T_2$ & 1.5297 & 1.5297 & 1.5297 & 1.5297 \\
NDX UO call, $T_3$ & 1.0745 & 1.0745 & 1.0745 & 1.0745 \\
SPX DI put, $T_3$ & 3.1510 & 3.1510 & 3.1510 & 3.1510 \\
NDX DI put, $T_3$ & 5.3289 & 5.3289 & 5.3289 & 5.3289 \\
WO KO digital, $T_1$ & 6.8524 & 10.6117 & 13.7445 & 14.9976 \\
WO KO digital, $T_2$ & 7.6260 & 11.8861 & 16.0797 & 17.9209 \\
WO KO digital, $T_3$ & 8.7624 & 13.1924 & 18.0646 & 20.3894 \\
WO KI digital, $T_1$ & 3.3534 & 3.1318 & 2.9471 & 2.8732 \\
WO KI digital, $T_2$ & 7.2497 & 6.5581 & 5.8550 & 5.5415 \\
WO KI digital, $T_3$ & 14.4128 & 12.8829 & 11.1956 & 10.4004 \\
Exchange option, $T_3$ & 14.5120 & 10.2202 & 5.5274 & 3.2996 \\
WO call $1.05$, $T_1$ & 2.7225 & 4.0911 & 5.2316 & 5.6878 \\
WO call $1.05$, $T_2$ & 3.0171 & 4.7044 & 6.3833 & 7.1244 \\
WO call $1.05$, $T_3$ & 3.5931 & 5.6227 & 7.9042 & 9.0006 \\
WO call $1.10$, $T_1$ & 1.8625 & 2.9157 & 3.7933 & 4.1444 \\
WO call $1.10$, $T_2$ & 2.1930 & 3.5775 & 4.9628 & 5.5758 \\
WO call $1.10$, $T_3$ & 2.7725 & 4.5166 & 6.4901 & 7.4406 \\
WO call $1.20$, $T_1$ & 0.8356 & 1.4103 & 1.8892 & 2.0808 \\
WO call $1.20$, $T_2$ & 1.1279 & 2.0102 & 2.9042 & 3.3023 \\
WO call $1.20$, $T_3$ & 1.6272 & 2.8735 & 4.3038 & 4.9959 \\
WO digital $1.10$, $T_1$ & 14.4777 & 20.3102 & 25.1706 & 27.1147 \\
WO digital $1.10$, $T_2$ & 14.2529 & 20.0096 & 25.6093 & 28.0534 \\
WO digital $1.10$, $T_3$ & 14.5620 & 20.0612 & 26.0152 & 28.8402 \\
\midrule
Autocall reference & 14.6123 & 14.6926 & 14.9086 & 15.0396 \\
\bottomrule
\end{tabular}
\end{table}

The worst-of calls and knock-out digitals in \Cref{tab:expA_observable_prices} increase with dependence, while knock-in digitals and the exchange option decrease.  Single-name observables are the same in every scenario because the one-asset transitions do not depend on the coupling weights.

\begin{table}[ht]
\centering
\scriptsize
\setlength{\tabcolsep}{3pt}
\caption{Synthetic experiment: active observable positions in the four $n=100$ superhedges and in the low and high subhedges.  Positions with absolute value below $10^{-4}$ are omitted.}
\label{tab:expA_alpha_positions}
\begin{tabular}{lrrrrrr}
\toprule
 & \multicolumn{4}{c}{Superhedges} & \multicolumn{2}{c}{Subhedges} \\
\cmidrule(lr){2-5}\cmidrule(lr){6-7}
Instrument & Low & Medium & High & Very-high & Low & High \\
\midrule
WO call $1.00$, $T_1$ & --- & --- & --- & $+0.0899$ & --- & --- \\
WO call $1.00$, $T_3$ & --- & --- & --- & $+0.0030$ & --- & --- \\
SPX UO call, $T_1$ & $-0.3126$ & --- & --- & --- & --- & --- \\
SPX UO call, $T_2$ & $-0.0069$ & $-0.0041$ & $+0.0230$ & $+0.4174$ & --- & $+0.2094$ \\
SPX UO call, $T_3$ & $+0.0121$ & $+0.0075$ & --- & $+0.0185$ & --- & --- \\
NDX UO call, $T_1$ & --- & --- & --- & --- & $-0.1430$ & --- \\
NDX UO call, $T_2$ & $+0.0153$ & $+0.1583$ & $+0.0059$ & $+0.0033$ & --- & --- \\
NDX UO call, $T_3$ & $+0.3285$ & $+0.3620$ & $+0.5034$ & $+0.5037$ & --- & --- \\
SPX DI put, $T_3$ & $-0.0066$ & $-0.0038$ & --- & $-0.0001$ & $-0.7647$ & --- \\
NDX DI put, $T_3$ & $-0.9991$ & $-1.0002$ & $-1.0000$ & $-1.0000$ & $-0.7959$ & $-0.7959$ \\
WO KO digital, $T_1$ & $-0.0778$ & $-0.1015$ & $-0.0882$ & $-0.1526$ & $-0.1576$ & $-0.1009$ \\
WO KO digital, $T_2$ & $-0.0185$ & $-0.0567$ & $-0.0737$ & $-0.0763$ & $-0.0792$ & $-0.0211$ \\
WO KO digital, $T_3$ & --- & --- & --- & $-0.0013$ & --- & --- \\
WO KI digital, $T_1$ & $-0.0171$ & $-0.0013$ & --- & $-0.0018$ & $-0.0468$ & $-0.3440$ \\
WO KI digital, $T_2$ & $-0.0044$ & $-0.0038$ & --- & --- & $-0.0662$ & $-0.3462$ \\
WO KI digital, $T_3$ & $-0.0218$ & $-0.0206$ & --- & $-0.0219$ & $-0.4100$ & $-0.4300$ \\
Exchange option, $T_3$ & --- & --- & --- & $+0.0947$ & --- & --- \\
WO call $1.10$, $T_2$ & --- & --- & --- & $-0.0353$ & --- & --- \\
WO call $1.10$, $T_3$ & --- & --- & --- & $-0.0185$ & --- & --- \\
WO call $1.20$, $T_1$ & $-0.1746$ & --- & --- & $-0.0899$ & --- & --- \\
WO call $1.20$, $T_2$ & --- & --- & $-0.0063$ & $-0.0629$ & --- & $+0.0843$ \\
WO call $1.20$, $T_3$ & --- & --- & --- & $+0.1066$ & --- & --- \\
WO digital $1.10$, $T_2$ & --- & --- & --- & $+0.0004$ & --- & --- \\
WO digital $1.10$, $T_3$ & --- & --- & --- & $+0.0002$ & --- & --- \\
\bottomrule
\end{tabular}
\end{table}

Twenty-four of the 30 observables carry a position above $10^{-4}$ in at least one of the eight certificates with exact prices, of which \Cref{tab:expA_alpha_positions} shows six; the other six, the worst-of call struck at $1.00$ at $T_2$, the three struck at $1.05$, the one struck at $1.10$ at $T_1$ and the worst-of digital at $1.10$ at $T_1$, carry none.  The worst-of calls struck above $1.00$ and the digital at $1.10$ carry small positions: the largest, $-0.1746$, is the worst-of call struck at $1.20$ at $T_1$ in the low superhedge.  Every superhedge is short the NDX down-and-in put, with positions between $-1.0002$ and $-0.9991$, short the $T_1$ and $T_2$ knock-out digitals, and long the NDX up-and-out call at $T_3$, with positions from $+0.3285$ to $+0.5037$.  Every subhedge holds the same $-0.7959$ of the NDX down-and-in put and is short the $T_1$ knock-out digital and the $T_3$ knock-in digital, the last with positions from $-0.4341$ to $-0.4100$.  Economically, the binding instruments are those that price the worst-of barrier events the autocall depends on: the digitals pin the probabilities of an early knock-out and of a knock-in, while the down-and-in put controls the downside participation at $T_3$.  Each up-and-out call at $T_1$ depends on one $T_1$ level alone, so its position, $-0.3126$ for SPX in the low superhedge and $-0.1430$ for NDX in the low subhedge, can move into the $T_1$ marginal potential without changing the hedge or its cost and is not identified.  With $\pm5\%$ bands the high-scenario certificates hold similar positions to those with exact prices: apart from these two calls, no position differs by more than $0.09$.

\subsection{Grid study in the synthetic experiment}
\label{app:grid_synthetic}

The synthetic experiment was solved and certified on grids with $n=15$, $20$, $30$, $40$, $50$, $70$ and $100$ nodes per marginal,
each with its own reference law built as in \Cref{subsec:grid_consistent_diagnostic}.
\Cref{tab:expA_grid_study} gives the tightening of every case on every grid,
and \Cref{fig:grid_intervals}(a) the certified intervals of the high scenario.
Every endpoint has residuals below $10^{-9}$;
over the 98 bounds the worst strong-duality gap is $8.5\times10^{-11}$ and the worst pathwise-dominance violation $1.8\times10^{-13}$.
In the high scenario, the reference price falls from 15.6594 at $n=15$ to 14.9086 at $n=100$ and 14.9011 at $n=280$,
the last computed from the reference law alone.
Between $n=70$ and $n=100$, the high-scenario reference price decreases from $14.9161\%$ to $14.9086\%$ of notional, a small change of approximately $0.0075$ percentage points ($0.75$ basis points of notional).
Between $n=70$ and $n=100$ no bound moves by more than 0.05 percentage points and no tightening by more than 0.2.
On grids of the same sizes with nodes on the barrier levels instead, solved and certified in the same way,
the nodes at $B_{\mathrm{KO}}$ and $B_{\mathrm{KI}}$ carry the mass of cells that extend past the barriers,
so knock-out and knock-in are overstated by amounts of the order of the cell width:
the high-scenario reference price rises from 11.5543 at $n=15$ to 14.3397 at $n=100$ and 14.6984 at $n=280$,
and the bounds move with it.
Their tightening at $n=100$ nevertheless differs from \Cref{tab:expA_bounds} by at most 1.0 percentage points.

With the high-scenario prices in $\pm2.5\%$ and $\pm1\%$ bands, each with an absolute half-width floor of $10^{-4}$ of notional, the tightening at $n=100$ is 54.1\% and 57.5\%
(dashed and dotted in \Cref{fig:grid_intervals}(a)):
the bands keep 81\%, 90\% and 96\% of the tightening of the exact prices at $\pm5\%$, $\pm2.5\%$ and $\pm1\%$,
and on every grid the narrower band gives the narrower interval, each containing the reference price.

\begin{table}[ht]
\centering
\scriptsize
\setlength{\tabcolsep}{3.5pt}
\caption{Synthetic experiment: tightening of the marginals-only width on each grid, and the autocall price under the high-scenario reference law in percent of notional.  The column ``High, $\pm5\%$'' imposes the 30 high-scenario prices as $\pm5\%$ bands.}
\label{tab:expA_grid_study}

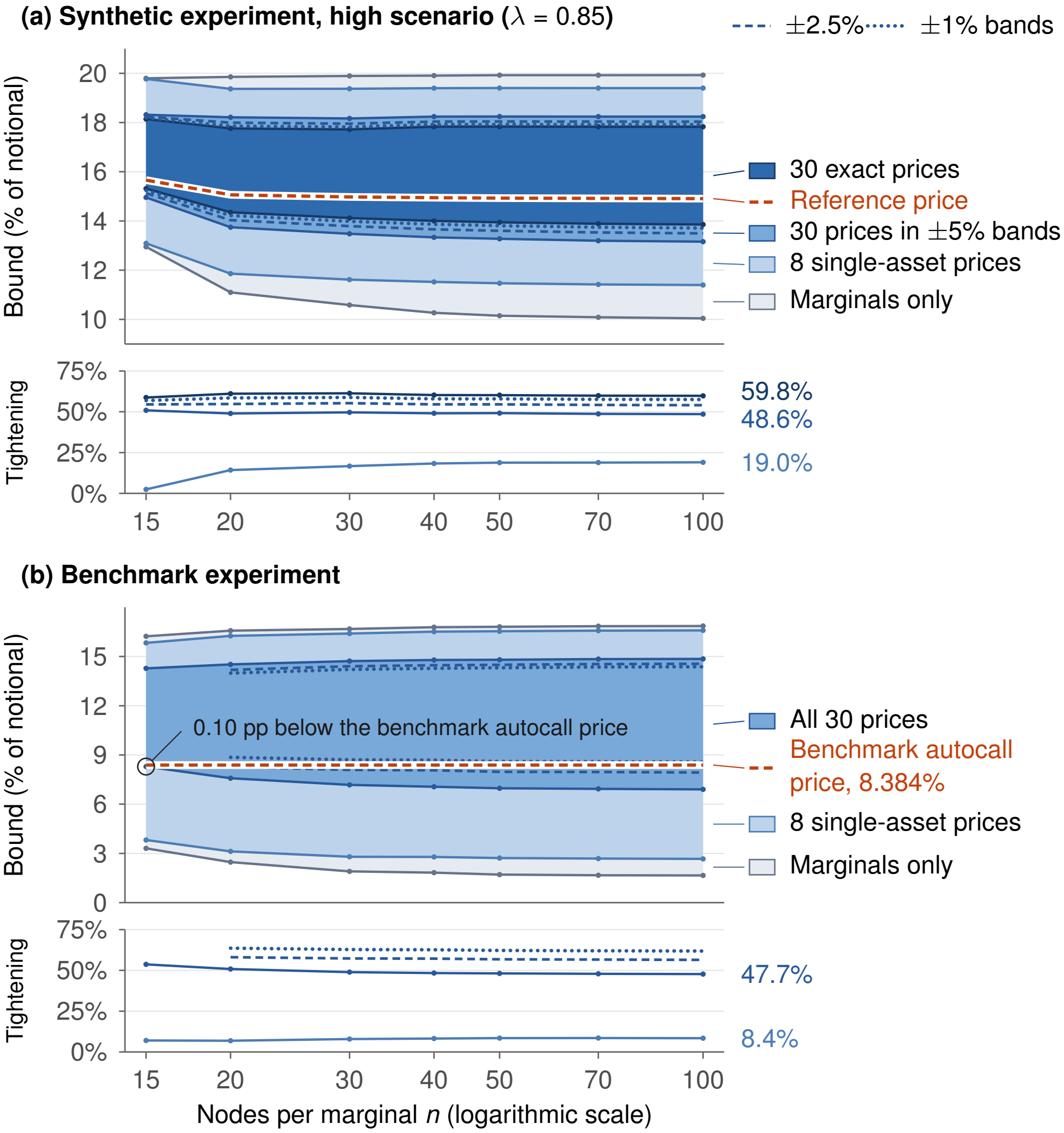
\caption{Certified intervals against the nodes per marginal $n$, on a logarithmic axis, in the high scenario of the synthetic experiment (a) and in the benchmark experiment (b), in percent of notional.
Each shaded region runs from the lower to the upper bound of one case; darker regions impose more observable prices and lie inside the lighter ones.
The blue dashed and dotted lines are the bounds with the 30 prices in $\pm2.5\%$ and $\pm1\%$ bands; in (b) they start at $n=20$, since no law on the 15-node grid meets them.
The vermilion dashed line is the autocall price under the reference law of each grid in (a) and the benchmark autocall price in (b).
The strip below each panel shows the tightening, the reduction of the marginals-only width.
In (b) the circle marks the lower bound with all 30 prices at $n=15$, which lies $0.10$ percentage points below the benchmark autocall price.}
\label{fig:grid_intervals}
\end{figure}

\subsection{Forward-starting calls}

The main experiments use the 30-instrument sets of \Cref{subsec:observable_family}, without forward-starting calls.
For a supplementary synthetic check, we add the two payoffs
\begin{align}
    \Psi^{\mathrm{FS}}_{1,t}(X)
    &:= D_t\bigl(\min(Y_{t,\mathrm{SPX}},Y_{t,\mathrm{NDX}})\nonumber\\
    &\qquad\quad{}-\min(Y_{1,\mathrm{SPX}},Y_{1,\mathrm{NDX}})\bigr)^+,
    && t=2,3.
\label{eq:fs_observable}
\end{align}
The superscript FS denotes forward-starting.
The payoffs \eqref{eq:fs_observable} are continuous and dominated by a finite sum of single-asset payoffs, so they are admissible in the sense of \Cref{def:admissible_observable}.
Each call depends on both assets at two dates, and the solver of \cite{ColGenMartingaleLaws2026} prices these payoffs only on small grids.
With all 32 instruments, the bounds of the four scenarios on the grids with $n=15$ and $n=20$ agree with the 30-instrument bounds to $2.6\times10^{-14}$.
On the grids with nodes on the barrier levels, they lower the very-high upper bound by $1.8\times10^{-5}$ at $n=15$ and by $3.5\times10^{-6}$ at $n=20$,
and on coarser grids of that kind with $n=7$ and $n=10$ nodes and support $[0.40,2.20]$ they tighten the bounds by up to 0.22 percentage points.

\subsection{Grid study in the benchmark experiment}
\label{app:grid_benchmark}

The benchmark experiment was also solved and certified on grids with $n=15$, $20$, $30$, $40$, $50$ and $70$ nodes per marginal,
built by the same construction and with the same 30 price bands.
\Cref{tab:expB_grid_intervals} and \Cref{fig:grid_intervals}(b) collect the certified intervals on all seven grids,
and \Cref{tab:expB_grid_hedge} the observable positions of the certificates with all 30 prices at $n=15$, $30$ and $100$.
Every endpoint has residuals below $10^{-9}$;
over the 42 bounds the worst strong-duality gap is $6.4\times10^{-11}$
and the worst pathwise-dominance violation $1.8\times10^{-13}$.

The same 30 prices were also imposed in $\pm2.5\%$ and $\pm1\%$ bands, each with an absolute half-width floor of $10^{-4}$ of notional
(dashed and dotted in \Cref{fig:grid_intervals}(b)).
On the 15-node grid no law meets either, as the outer bound of the SPX down-and-in put predicts,
and the solver ends its first phase with a Farkas certificate of infeasibility;
from $n=20$ on every bound is certified.
In $\pm2.5\%$ bands the 100-node interval is $[7.9309\%, 14.5529\%]$, 56.5\% narrower than with the marginals alone,
and every interval contains the benchmark autocall price, at $n=20$ by $0.11$ percentage points and at $n=100$ by $0.45$.
In $\pm1\%$ bands the 100-node interval is $[8.5716\%, 14.3729\%]$, 61.8\% narrower,
but every lower bound exceeds the benchmark autocall price, by $0.47$ percentage points at $n=20$ and $0.19$ at $n=100$.
Since the $\pm1\%$ problems have solutions, the 30 prices can be met within $\pm1\%$; what these bands exclude is the benchmark autocall price.
Between $\pm1\%$ and $\pm2.5\%$ the lower bound is linear in the relative band half-width:
the $\pm1\%$ subhedge, with its positions valued at the edges of the wider bands, bounds it from below,
a mixture of the optimal laws of the two widths bounds it from above,
and the two bounds agree to within $10^{-4}$ percentage points on every grid.
The exception is the 70-node grid below $\pm1.12\%$:
there the absolute half-width of the $T_3$ NDX up-and-out call's price band remains at $10^{-4}$ of notional up to a relative half-width of $1.08\%$,
the mixture misses it by up to $2.3\times10^{-6}$, and only the subhedge bound holds.
\Cref{tab:expB_autocall_bands} reports, for each grid, the narrowest uniform relative bands with which the certified interval contains the benchmark autocall price,
and those with which it contains a price within one standard error of it, in $[8.339\%,8.429\%]$.
All upper bounds with $\pm1\%$ bands exceed $8.429\%$, so only the lower bound matters:
it must be at most $8.384\%$ for the first column and at most $8.429\%$ for the second.
The minimum band for the point price changes by $0.06$ percentage points from $n=70$ to $n=100$,
so it reflects how closely the benchmark autocall price agrees with the 30 prices rather than the grid.
Attributing the remaining gap to particular observable prices would need an error estimate or quote width for each, which single model values do not provide.
The observable positions of the 100-node certificates barely depend on the band width:
the superhedge holds the same positions in all three bands, and the subhedge holds ten instruments in each, nine of them the same.

Suppose the observable bands are set by executable broker bid and offer levels.
The lower bound is the cost of the subhedge,
which combines static vanilla strips, observable positions and conditional dynamic positions
and whose payoff is at most that of the autocallable on every path of the grid.
A model price below the lower bound is therefore below the cost of a portfolio that the autocallable dominates,
which points to an inconsistency between the pricing model and the market cost of hedging the product.
For a dealer selling the autocallable, this is a reason to quote more conservatively,
since the pricing model may understate the cost of managing the exposure.
The gap may also suggest a statistical arbitrage opportunity if it survives bid-ask spreads and other trading costs,
the participant is confident in the model calibration and autocall valuation,
and the required trades can be executed.
The first step is then to recheck the model price and the band widths:
the gap should persist once calibration, discretization and numerical errors are taken into account,
and on its own the certified interval is not an executable bid-ask spread.
Here the observable prices are single model values in declared bands,
so the $\pm1\%$ exclusion illustrates this use without establishing a market arbitrage.

\begin{table}[htbp]
\centering
\small
\caption{Benchmark experiment: narrowest uniform relative observable-price bands with which the certified interval contains the benchmark autocall price $8.384\%$,
and with which it contains a price within one Monte Carlo standard error of it, in $[8.339\%,8.429\%]$.
Values are rounded up to the nearest $0.01$ percentage point of relative band half-width, so each listed band suffices; each observable-price half-width is also at least $10^{-4}$ in fraction of notional.}
\label{tab:expB_autocall_bands}
\begin{tabular}{rrr}
\toprule
Grid & Benchmark price & Within one standard error \\
\midrule
$n=20$ & $\pm2.22\%$ & $\pm2.10\%$ \\
$n=30$ & $\pm1.79\%$ & $\pm1.68\%$ \\
$n=40$ & $\pm1.73\%$ & $\pm1.63\%$ \\
$n=50$ & $\pm1.53\%$ & $\pm1.42\%$ \\
$n=70$ & $\pm1.50\%$ & $\pm1.39\%$ \\
$n=100$ & $\pm1.44\%$ & $\pm1.34\%$ \\
\bottomrule
\end{tabular}
\end{table}

\begin{table}[htbp]
\centering
\small
\setlength{\tabcolsep}{4pt}
\caption{Benchmark experiment: certified bounds on the seven grids, in percent of notional.  The last column is the benchmark autocall price $8.3840\%$ minus the lower bound with all 30 prices, in percentage points.}
\label{tab:expB_grid_intervals}
\begin{tabular}{lrrrrrrr}
\toprule
& \multicolumn{2}{c}{Marginals only} & \multicolumn{2}{c}{8 single-asset prices} & \multicolumn{2}{c}{All 30 prices} & \\
\cmidrule(lr){2-3}\cmidrule(lr){4-5}\cmidrule(lr){6-7}
Grid & Lower & Upper & Lower & Upper & Lower & Upper & Benchmark $-$ lower \\
\midrule
$n=15$ & 3.3066 & 16.2319 & 3.8150 & 15.8315 & 8.2886 & 14.2764 & $+0.10$ \\
$n=20$ & 2.4675 & 16.5732 & 3.1223 & 16.2581 & 7.5822 & 14.5166 & $+0.80$ \\
$n=30$ & 1.9017 & 16.6778 & 2.7940 & 16.4016 & 7.1729 & 14.7182 & $+1.21$ \\
$n=40$ & 1.8264 & 16.7843 & 2.7798 & 16.5113 & 7.0617 & 14.7851 & $+1.32$ \\
$n=50$ & 1.7086 & 16.8115 & 2.7166 & 16.5411 & 6.9698 & 14.7987 & $+1.41$ \\
$n=70$ & 1.6644 & 16.8463 & 2.6840 & 16.5739 & 6.9329 & 14.8437 & $+1.45$ \\
$n=100$ & 1.6539 & 16.8604 & 2.6632 & 16.5901 & 6.9041 & 14.8535 & $+1.48$ \\
\bottomrule
\end{tabular}
\end{table}

The benchmark autocall price does not depend on the grid.
Each refinement widens every interval:
the largest move of any bound is $0.84$ percentage points, from $n=15$ to $n=20$,
and from $n=40$ on no refinement moves a bound by more than $0.12$ percentage points.
A finer grid offers more laws, so the widening is expected;
the grids are not nested, however, because the marginals are rebuilt for each grid,
so a refinement could narrow an interval, and none of the 18 pairs of consecutive intervals does.
All 30 prices narrow the marginals-only interval by $53.7\%$, $50.8\%$, $48.9\%$, $48.4\%$, $48.2\%$, $47.9\%$, $47.7\%$ at $n=15$, $20$, $30$, $40$, $50$, $70$ and $100$,
and the eight single-asset prices by $7.0\%$, $6.9\%$, $7.9\%$, $8.2\%$, $8.5\%$, $8.5\%$, $8.4\%$.
The constructed grid laws price the autocall between $8.6973\%$ and $9.5331\%$, inside every marginals-only interval.

The benchmark autocall price lies inside all 21 intervals.
The outer attainable bounds (\Cref{tab:expB_observables}) still show a grid effect:
at $n=15$ the benchmark price of the SPX down-and-in put lies $4.76\%$ above the largest value the exact marginals allow,
so no uniform band narrower than $4.54\%$ is feasible on that grid,
and with $\pm5\%$ bands both band sides can bind for 26 of the 30 instruments, against 27 at $n=30$ and $n=100$.

\begin{table}[htbp]
\centering
\small
\setlength{\tabcolsep}{4pt}
\caption{Benchmark experiment: observable positions $\alpha$ with $|\alpha|>10^{-4}$ in the certificates with all 30 prices at $n=15$, $30$ and $100$.  Positions are held in the subhedge for a lower bound and in the superhedge for an upper bound.}
\label{tab:expB_grid_hedge}
\begin{tabular}{lrrrrrr}
\toprule
 & \multicolumn{2}{c}{$n=15$} & \multicolumn{2}{c}{$n=30$} & \multicolumn{2}{c}{$n=100$} \\
\cmidrule(lr){2-3}\cmidrule(lr){4-5}\cmidrule(lr){6-7}
Instrument & Lower & Upper & Lower & Upper & Lower & Upper \\
\midrule
WO call $1.05$, $T_3$ & --- & --- & $-0.5230$ & --- & $-0.5619$ & --- \\
WO call $1.20$, $T_2$ & $+0.1430$ & --- & $+0.0722$ & --- & $+0.0679$ & --- \\
NDX UO call, $T_2$ & --- & $+0.1422$ & --- & $+0.1805$ & --- & $+0.2182$ \\
NDX UO call, $T_3$ & --- & $+0.6445$ & --- & $+0.4445$ & --- & $+0.6388$ \\
SPX UO call, $T_2$ & $+0.1430$ & $+0.0717$ & $+0.1762$ & $+0.0485$ & $+0.1784$ & $+0.0028$ \\
SPX UO call, $T_3$ & --- & $+0.0847$ & --- & $+0.0409$ & --- & --- \\
NDX DI put, $T_3$ & $-0.4219$ & $-1.0000$ & $-0.7159$ & $-1.0000$ & $-0.7525$ & $-1.0000$ \\
SPX DI put, $T_3$ & --- & $-0.4015$ & --- & --- & --- & --- \\
WO KO digital, $T_1$ & $-0.1011$ & $-0.0765$ & $-0.0933$ & $-0.0765$ & $-0.0907$ & $-0.0765$ \\
WO KO digital, $T_2$ & $-0.0479$ & $-0.0765$ & $-0.0169$ & $-0.0765$ & $-0.0180$ & $-0.0765$ \\
WO KI digital, $T_1$ & $-0.0815$ & --- & $-0.1301$ & --- & $-0.2720$ & --- \\
WO KI digital, $T_2$ & $-0.1412$ & $-0.0304$ & $-0.2297$ & $-0.0054$ & $-0.2636$ & --- \\
WO KI digital, $T_3$ & $-0.4851$ & --- & $-0.3852$ & --- & $-0.3869$ & --- \\
Exchange option, $T_3$ & --- & --- & $-0.5230$ & --- & $-0.5619$ & --- \\
\midrule
Active positions & 8 & 9 & 10 & 8 & 10 & 6 \\
\bottomrule
\end{tabular}
\end{table}

\Cref{tab:expB_grid_hedge} shows the structure described in \Cref{sec:dual_hedges}:
from $n=30$ on the subhedges hold the exchange option and the $T_3$ worst-of call at $1.05$ in equal amounts,
$-0.5230$ at $n=30$,
while on the coarsest grid the largest position of the subhedge is the $T_3$ worst-of knock-in digital
($-0.4851$ at $n=15$).

\subsection{Repriced marginals}

An alternative construction keeps the nodes of each barrier-aware coarse marginal, without the scaling of \Cref{subsec:external_benchmark},
and solves for the node masses that give the forward as the mean and reprice every interior call of the coarse marginal.
From $n=40$ on this requires a negative mass at the lowest NDX $T_3$ nodes,
$-1.662\times10^{-3}$ at 40 to 70 nodes and $-3.194\times10^{-2}$ at 80 to 100 nodes,
so the reported grids use the scaled construction.
At $n=15$, $20$ and $30$, where both constructions exist,
the bounds of the two differ by at most 0.36 percentage points,
and the six 15-node bounds computed on the repriced marginals are the cross-checks of \Cref{app:implementation}.
With all 30 prices the 15-node interval on the repriced marginals excludes the benchmark autocall price by 0.08 percentage points.

\subsection{Attainable prices in the benchmark experiment}

\Cref{tab:expB_observables} lists the benchmark prices
together with the outer bounds of their attainable prices at $n=15$, $30$ and $100$,
as discussed in \Cref{subsec:external_benchmark}.

\begin{table}[htbp]
\centering
\scriptsize
\setlength{\tabcolsep}{3.5pt}
\caption{Benchmark experiment: benchmark prices and outer bounds for the attainable prices on three grids, in percent of notional.
Each outer bound is computed exactly in a relaxation restricted to the dates and assets on which the instrument depends, and contains the full-history finite-grid attainable range.
``Sides'' counts the sides of the $\pm5\%$ band that lie inside the outer bound and can therefore bind, at $n=15$, $30$ and $100$;
an arrow marks an outer bound that the benchmark price lies above ($\uparrow$) or below ($\downarrow$).
Pinned instruments have a single attainable value.}
\label{tab:expB_observables}
\begin{tabular}{lrrrrrrrc}
\toprule
 &  & \multicolumn{2}{c}{$n=15$} & \multicolumn{2}{c}{$n=30$} & \multicolumn{2}{c}{$n=100$} &  \\
\cmidrule(lr){3-4}\cmidrule(lr){5-6}\cmidrule(lr){7-8}
Instrument & Benchmark & Min & Max & Min & Max & Min & Max & Sides \\
\midrule
WO call $1.00$, $T_1$ & 8.0265 & 0.9605 & 8.8883 & 0.9316 & 8.9018 & 0.9257 & 8.9046 & 2/2/2 \\
WO call $1.00$, $T_2$ & 12.5887 & 1.6003 & 13.8024 & 1.5851 & 13.8369 & 1.5766 & 13.8447 & 2/2/2 \\
WO call $1.00$, $T_3$ & 16.4856 & 2.3259 & 17.8911 & 2.2485 & 17.9457 & 2.2356 & 17.9626 & 2/2/2 \\
WO call $1.05$, $T_1$ & 5.4782 & 0.1011 & 6.1789 & 0.0722 & 6.1924 & 0.0663 & 6.1952 & 2/2/2 \\
WO call $1.05$, $T_2$ & 10.0256 & 0.5414 & 11.1145 & 0.5262 & 11.1490 & 0.5177 & 11.1568 & 2/2/2 \\
WO call $1.05$, $T_3$ & 13.9654 & 1.1970 & 15.2558 & 1.1196 & 15.3104 & 1.1067 & 15.3274 & 2/2/2 \\
WO call $1.10$, $T_1$ & 3.4475 & 0.0000 & 3.9104 & 0.0000 & 3.9216 & 0.0000 & 3.9216 & 2/2/2 \\
WO call $1.10$, $T_2$ & 7.7513 & 0.0483 & 8.6846 & 0.0331 & 8.7191 & 0.0246 & 8.7269 & 2/2/2 \\
WO call $1.10$, $T_3$ & 11.6478 & 0.4379 & 12.8081 & 0.3604 & 12.8627 & 0.3476 & 12.8796 & 2/2/2 \\
WO call $1.20$, $T_1$ & 1.1199 & 0.0000 & 1.3214 & 0.0000 & 1.3325 & 0.0000 & 1.3325 & 2/2/2 \\
WO call $1.20$, $T_2$ & 4.2122 & 0.0000 & 4.7329 & 0.0000 & 4.7417 & 0.0000 & 4.7417 & 2/2/2 \\
WO call $1.20$, $T_3$ & 7.6785 & 0.0000 & 8.5206 & 0.0000 & 8.5544 & 0.0000 & 8.5713 & 2/2/2 \\
NDX UO call, $T_1$ & 3.4832 & \multicolumn{2}{c}{3.4981 (pinned)$^{\downarrow}$} & \multicolumn{2}{c}{3.4981 (pinned)$^{\downarrow}$} & \multicolumn{2}{c}{3.4981 (pinned)$^{\downarrow}$} & 0/0/0 \\
NDX UO call, $T_2$ & 1.6995 & 0.4474 & 2.1928 & 0.4170 & 2.1928 & 0.3984 & 2.1928 & 2/2/2 \\
NDX UO call, $T_3$ & 0.9247 & 0.0000 & 1.5816 & 0.0000 & 1.5816 & 0.0000 & 1.5816 & 2/2/2 \\
SPX UO call, $T_1$ & 4.8600 & \multicolumn{2}{c}{4.8649 (pinned)$^{\downarrow}$} & \multicolumn{2}{c}{4.8649 (pinned)$^{\downarrow}$} & \multicolumn{2}{c}{4.8649 (pinned)$^{\downarrow}$} & 0/0/0 \\
SPX UO call, $T_2$ & 2.8520 & 1.8574 & 3.2470 & 1.7580 & 3.2470 & 1.7378 & 3.2470 & 2/2/2 \\
SPX UO call, $T_3$ & 1.4529 & 0.0549 & 2.1433 & 0.0523 & 2.1433 & 0.0290 & 2.1433 & 2/2/2 \\
NDX DI put, $T_3$ & 7.8716 & 7.2082 & 9.0882 & 7.2082 & 9.2983 & 7.2082 & 9.3558 & 2/2/2 \\
SPX DI put, $T_3$ & 5.6396 & 5.1714 & 5.3834$^{\uparrow}$ & 5.1714 & 6.4963 & 5.1714 & 6.7232 & 1/2/2 \\
WO KO digital, $T_1$ & 13.5315 & 0.0000 & 14.9384 & 0.0000 & 14.9384 & 0.0000 & 14.9384 & 2/2/2 \\
WO KO digital, $T_2$ & 28.1034 & 0.0000 & 32.2775 & 0.0000 & 32.2775 & 0.0000 & 32.2775 & 2/2/2 \\
WO KO digital, $T_3$ & 34.5773 & 0.0000 & 39.0487 & 0.0000 & 39.0487 & 0.0000 & 39.0487 & 2/2/2 \\
WO digital $1.10$, $T_1$ & 34.4331 & 0.0000 & 39.1337 & 0.0000 & 39.1337 & 0.0000 & 39.1337 & 2/2/2 \\
WO digital $1.10$, $T_2$ & 42.2666 & 3.6203 & 45.9058 & 3.6203 & 45.9058 & 3.6203 & 45.9058 & 2/2/2 \\
WO digital $1.10$, $T_3$ & 44.3849 & 11.2434 & 47.0502 & 11.2434 & 47.0502 & 11.2434 & 47.0502 & 2/2/2 \\
WO KI digital, $T_1$ & 5.6597 & 5.4187 & 8.8948 & 5.4187 & 8.8948 & 5.4187 & 8.8948 & 1/1/1 \\
WO KI digital, $T_2$ & 9.7175 & 9.1845 & 15.6081 & 9.1845 & 15.6081 & 9.1845 & 15.6081 & 2/2/2 \\
WO KI digital, $T_3$ & 12.1254 & 11.5002 & 19.8807 & 11.5002 & 19.8807 & 11.5002 & 19.8807 & 2/2/2 \\
Exchange option, $T_3$ & 5.3570 & 3.6482 & 27.5739 & 3.2545 & 27.6514 & 3.1123 & 27.6642 & 2/2/2 \\
\bottomrule
\end{tabular}
\end{table}

\clearpage

\section*{Acknowledgments}

CC, PD and YS thank their colleagues in Quantitative Trading \& Research, Equity Derivatives Group and Global Technology Applied Research at JPMorganChase for their support.

\section*{Disclaimer}
This paper was prepared for informational purposes by the Global Technology Applied Research center and the Quantitative Trading \& Research group of JPMorgan Chase \& Co. This paper is not a product of the Research Department of JPMorgan Chase \& Co. or its affiliates. Neither JPMorgan Chase \& Co. nor any of its affiliates makes any explicit or implied representation or warranty and none of them accept any liability in connection with this paper, including, without limitation, with respect to the completeness, accuracy, or reliability of the information contained herein and the potential legal, compliance, tax, or accounting effects thereof. This document is not intended as investment research or investment advice, or as a recommendation, offer, or solicitation for the purchase or sale of any security, financial instrument, financial product or service, or to be used in any way for evaluating the merits of participating in any transaction.

\bibliography{biblio}

\end{document}